\documentclass[12pt,onecolumn,a4paper,unpublished]{quantumarticle}
\pdfoutput=1 
\usepackage[T1]{fontenc}
\usepackage{makecell}
\usepackage{tikz}
\usetikzlibrary{positioning, calc}
\usetikzlibrary{calc}
\usetikzlibrary{arrows}
\usepackage{tikz-3dplot}
\usepackage{graphicx}
\usepackage{mdwlist}
\usepackage[dvipsnames]{xcolor}
\usepackage{amssymb}
\usepackage{physics}
\usepackage{amsmath}
\usepackage{array}
\usepackage{doi}
\usepackage{url}
\usepackage{comment}
\usepackage[capitalize,nameinlink]{cleveref}
\hypersetup{colorlinks={true},linkcolor={blue},citecolor=red}

\usepackage[numbers,sort&compress]{natbib}
\usetikzlibrary{fadings}
\usetikzlibrary{decorations.pathmorphing}
\usepackage{mathrsfs}
\usepackage{authblk}
\usepackage[mathscr]{euscript}
\usepackage{enumitem}

\newcommand{\id}{\mathbb{I}}

\DeclareMathAlphabet\mathbfcal{OMS}{cmsy}{b}{n}

\usetikzlibrary{decorations.pathreplacing}
\tikzset{snake it/.style={decorate, decoration=snake}}

\usetikzlibrary{decorations.pathreplacing,decorations.markings}

\tikzset{
    >=stealth',
    punkt/.style={
           rectangle,
           rounded corners,
           draw=black, very thick,
           text width=6.5em,
           minimum height=2em,
           text centered},
    pil/.style={
           ->,
           thick,
           shorten <=2pt,
           shorten >=2pt,},
  on each segment/.style={
    decorate,
    decoration={
      show path construction,
      moveto code={},
      lineto code={
        \path [#1]
        (\tikzinputsegmentfirst) -- (\tikzinputsegmentlast);
      },
      curveto code={
        \path [#1] (\tikzinputsegmentfirst)
        .. controls
        (\tikzinputsegmentsupporta) and (\tikzinputsegmentsupportb)
        ..
        (\tikzinputsegmentlast);
      },
      closepath code={
        \path [#1]
        (\tikzinputsegmentfirst) -- (\tikzinputsegmentlast);
      },
    },
  },
  mid arrow/.style={postaction={decorate,decoration={
        markings,
        mark=at position .5 with {\arrow[#1]{stealth'}}
      }}}
}

\usepackage{hyperref}
\usepackage{slashed}
\usepackage{float} 
\usepackage{subcaption}

\newtheorem{theorem}{Theorem}

\newtheorem{assumption}[theorem]{Assumption}

\newtheorem{corollary}[theorem]{Corollary}

\newtheorem{definition}[theorem]{Definition}

\newtheorem{lemma}[theorem]{Lemma}

\newenvironment{proof}[1][Proof]{\noindent\textbf{#1. }}{\ \rule{0.5em}{0.5em}}
\usepackage{etoolbox}
\newcommand{\reportnumber}{CERN-TH-2026-338}

\makeatletter
\pretocmd{\@maketitle}{%
    \noindent\hfill{\small\reportnumber}\par
}{}{}
\makeatother

\begin{document}

\title{A magic-based black hole decoder}

\author[a, b]{Lana Bozanic}
\email{lbozanic@perimeterinstitute.ca}
\orcid{0009-0005-2293-8328}

\author[a]{Kenneth Higginbotham}
\email{khigginbotham1@perimeterinstitute.ca}
\orcid{0000-0002-4606-4144}

\author[a, c]{Alex May}
\email{amay@perimeterinstitute.ca}
\orcid{0000-0002-4030-5410}

\author[a,d]{Chris Waddell}
\email{christopher.neil.h.waddell@cern.ch}
\orcid{0000-0002-5972-6151}

\affiliation[a]{Perimeter Institute for Theoretical Physics, Waterloo, ON N2L 2Y5, Canada}
\affiliation[b]{Department of Physics and Astronomy, University of Waterloo, Waterloo,
ON, N2L 3G1, Canada}
\affiliation[c]{Institute for Quantum Computing, University of Waterloo, Waterloo, Ontario N2L 3G1, Canada}
\affiliation[d]{Theoretical Physics Department, CERN, 1211 Geneva 23, Switzerland}

\abstract{The complexity of quantum states and transformations has been raised several times in the context of understanding deep puzzles surrounding gravity and black holes. 
A natural object sitting at the interface of state and unitary complexity is the Choi problem, which asks about the relative complexity of an isometry $V$ and its Choi state $| \Psi^V \rangle = \mathcal{I}\otimes V | \Psi^+ \rangle$.
This problem has also appeared under the name of ``restricted vs unrestricted complexity'' in the context of the python's lunch conjecture, where applying the inverse $V^{\dagger}$ corresponds to decoding information stored within a lunch geometry. 
As well, for highly scrambled black holes, black hole decoding can also be reduced to the Choi problem.
In this work, we give a new relationship between the complexity of preparing a Choi state $|\Psi^{V} \rangle$, and the complexity of applying the corresponding Choi isometry $V$. 
We show that if an $n$ qubit Choi state $|\Psi^V \rangle$ can be prepared using a Clifford+$T$ circuit with $T$-count $\nu$, then the unitary $V$ has complexity at most $O(n^2/\log n)+O(\nu4^{\nu})$. 
This shows that low magic Choi states correspond to simple isometries. 
This shows highly scrambled black hole states with low magic, and python's lunch states with low magic, are easy to decode.
We also revisit a Choi decoding algorithm given earlier in the context of the python's lunch problem, and comment on the decoding complexity upper bounds that it gives from the perspective of the Choi problem and state preparation circuits.
}

\maketitle

\tableofcontents

\section{Introduction}

The effort to understand the complexity of quantum states and transformations is closely tied to deep puzzles surrounding gravity and black holes \cite{brown2020python, yoshida2017efficient, kim2020ghost, hayden2007black, harlow2013quantum, bouland2019computational}.
Aside from elucidating the potential role of complexity in resolving these puzzles in gravity, the problems defined in the gravity context have served as inspiration for objects studied by complexity theorists and cryptographers \cite{aaronson2016complexity, bostanci2023unitary, brakerski2022computational}, and indeed have been one motivation for the development of this area of complexity theory. 
Here, we continue this interplay between gravity and cryptography by investigating what we call the Choi problem, but which is also referred to as \emph{restricted vs unrestricted complexity} \cite{brown2020python}.
We give a new algorithm for solving instances of the Choi problem based on the amount of magic in an associated state preparation circuit, and clarify how the algorithm and complexity upper bound of \cite{brown2020python} relate to the architecture of this circuit.

The Choi problem is specified as follows. 
Consider an isometry $V_{R'\rightarrow R}$ and its associated Choi state
\begin{align}
    \ket{\Psi^V}_{LR}=\mathcal{I}_L\otimes V_{R'\rightarrow R}\ket{\Psi^+}_{LR'} \: .
\end{align}
Here $L$ and $R'$ have the same dimension and $\ket{\Psi^+}_{LR'}$ is the maximally entangled state. 
The Choi state uniquely specifies the isometry $V$. 
This mapping between states and isometries is used throughout quantum information theory. 
The Choi problem asks about the (circuit) complexity of $| \Psi^V \rangle$ and how this can differ from the complexity of $V$. 
We know that the complexity of $V$ gives an upper bound on the complexity of $| \Psi^V \rangle$.\footnote{This is because we can prepare $| \Psi^V \rangle$ by preparing the maximally entangled state, which is easy, and then applying $V$ once.} 
It is possible however that the Choi state is much lower complexity than the associated isometry; we are interested in understanding when this occurs, and how large this gap in complexity can be.

The Choi problem is a natural question at the interface of state and unitary complexity. 
Additionally, the Choi problem is a special case of the Uhlmann problem \cite{bostanci2023unitary}, which plays a central role in the theory of fully quantum complexity and cryptography. 
In the gravity context, the Choi problem was raised in the context of the python's lunch conjecture \cite{brown2020python}. 
There, the gap between Choi state and unitary complexity is the origin of the hardness of decoding the lunch. 
Additionally, we emphasize that the origin of computational hardness in the context of the black hole decoding problem is also the Choi problem.\footnote{Note that while in the gravity picture black hole decoding is exactly decoding from within a python's lunch, at the circuit level these problems are defined differently, and their relationship is less apparent, though this relationship is implicit in earlier work (e.g. \cite{hayden2007black, yoshida2017efficient}). We will clarify this relationship at the circuit level in the main text.}

Given the central role of the Choi problem in black hole and python's lunch decoding, and its similarity to the cryptographically central Uhlmann problem, we look to better understand the Choi problem.
Specifically, we are interested in understanding which Choi states are much easier to prepare than their corresponding isometries are to apply.
Towards this, we give a new bound tying the complexity of the Choi state $| \Psi^V \rangle$ to the complexity of the isometry $V$.
Qualitatively, our bound expresses that if $| \Psi^V \rangle$ is a low-magic state, then $V$ is not too complex.\footnote{In fact, our bound is somewhat stronger when expressed in terms of the \emph{stabilizer dimension} of $| \Psi^V \rangle$ rather than the $T$-count, but since this is a less familiar notion we leave this variant to the main text.} 
\begin{theorem}
    Suppose the state $\ket{\psi}_{LR}$ can be prepared by a Clifford+$T$ circuit using $\nu$ $T$ gates, and that $\ket{\psi}_{LR}= | \Psi^V \rangle = V_{R'\rightarrow R}\ket{\Psi^+}_{LR'}$ is the Choi state for the isometry $V_{R'\rightarrow R}$. 
    Then $V_{R'\rightarrow R}$ has circuit complexity $O(n^2/\log(n))+O(\nu4^\nu)$. 
\end{theorem}

Our result has a number of implications. 
First, because of the role of the Choi problem in the python's lunch problem, our result shows that in (circuit models of) python's lunch geometries, decoding the lunch is easy unless the state of the lunch has sufficiently large magic, as measured by the $T$-count. 
Thus the python's lunch conjecture implies magic lower bounds in circuit models of holographic states. 
This reinforces recent discussions suggesting that magic plays an important role in the description of states in quantum gravity \cite{cao2025gravitational, cao2026state, basu2026stabilizer, bhattacharya2026stabilizer, Bettaque:2026vpl}. 

As well, in circuit models of black holes that are sufficiently scrambled, we find that in states with sufficiently low magic, decoding the Hawking radiation is easy.
Thus hardness of decoding these black holes implies magic lower bounds on black hole states, again in circuit models.\footnote{We leave open if similar magic lower bounds can be proven in CFT states. For example, work by \cite{white_conformal_2021} suggests such states have a large amount of magic.}
This extends a result of \cite{yoshida2021recovery}, which shows that with zero magic black hole decoding is easy, into a quantitative relation between magic and hardness of decoding.

In holography, entropic properties of the boundary state are related to aspects of bulk geometry by for instance the Ryu-Takayanagi formula \cite{Ryu:2006bv, Hubeny:2007xt, Lewkowycz:2013nqa, Faulkner:2013ana, Engelhardt:2014gca}. 
It is expected that properties of the boundary state related to complexity are also important for the understanding of bulk geometry \cite{susskind2016entanglement}.
The python's lunch conjecture is one entry in this complexity-geometry relationship: it relates bulk geometry to the complexity of a specific boundary reconstruction problem, which in our language is just the problem of applying the Choi unitary for the boundary state which describes the lunch. 
This means that understanding the Choi problem is closely tied to extracting beyond-entanglement geometric features of holographic states.
In particular, determining the bulk geometry given a boundary state involves, at minimum, understanding the complexity of the Choi problem given the Choi state. 

Our magic-based algorithm is one entry in the understanding of the complexity of the Choi problem. 
In \cite{brown2020python}, the authors give a decoding algorithm for the python's lunch problem, which in our language amounts to an algorithm for implementing the isometry $V_{R'\rightarrow R}$. 
The run time of their decoder is controlled by the number of projections appearing in a tensor network description of the python's lunch state.
Specifically, the run time of the decoder is like $O(2^{m/2})$, for $m$ the number of projections, which we refer to as the \emph{projective cost}.

To elevate this to a decoder for the Choi problem, we need to relate the projective tensor network picture to a unitary state preparation circuit, and understand the number of projections $m$ as a property of this unitary preparation circuit.
The work \cite{brown2020python} gives a method of moving from a unitary that prepares the Choi state by acting on both $L$ and $R'$ (the unrestricted unitary) to a circuit that acts only on $R'$, but uses projections in the circuit.
This involves a ``refoliation'' of the circuit, which we review in the main text.
In general, the optimal complexity upper bound from this decoding strategy is associated with the refoliation producing a tensor network with minimal projective cost. 
We point out two different refoliations applicable to general circuits, and note that they generically result in projective costs scaling with the width and height of the state preparation circuit respectively. 
We also comment on the dependence of the projective cost on more fine-grained characteristics of the circuit, i.e. the specific gates which appear. 
Together, these observations point to the richness of the Choi problem, for which we do not know of an always-optimal decoding strategy.

\section{Background and tools}

\subsection{Quantum information}

We label the dimension of a Hilbert space $\mathcal{H}_A$ by $d_A$, and the (base 2) log dimension by $n_A=\log d_A$.
Throughout this work $\log$ denotes the base 2 logarithm, while $\ln$ denotes the natural logarithm.
When considering entanglement across bipartitions of a quantum state $\ket{\psi}_{AB}$, we refer to entanglement across $A:B$ where the colon indicates the partitioning of the systems. 
To denote the maximally entangled state, we use the notation $\ket{\Psi^+}_{AB}$, so that
\begin{align}
    \ket{\Psi^+}_{AB}=\frac{1}{\sqrt{d}}\sum_x\ket{x}_A\ket{x}_B\: .
\end{align}
We make use of the transpose trick, 
\begin{align}
    \mathcal{O}_A\ket{\Psi^+}_{AB} = \mathcal{O}^T_B\ket{\Psi^+}_{AB} \: .
\end{align}
Given a quantum channel $\mathcal{N}_{B\rightarrow C}$, the Choi state of $\mathcal{N}_{B\rightarrow C}$ is defined as
\begin{align}
    \rho^{\mathcal{N}}_{AC} = \mathcal{N}_{B\rightarrow C}(\Psi^+_{AB}) \: .
\end{align}
The Choi state uniquely specifies the channel $\mathcal{N}$. 
We will usually be interested in the case where $\mathcal{N}$ is a unitary or an isometry and consequently the Choi state is pure.

Given a pure state $\ket{\psi}_{AC}$ with $A$ maximally mixed, there always exists an isometry $V_{B\rightarrow C}$, with $B$ the same dimension as $A$, such that $\ket{\psi}_{AC}=V_{B\rightarrow C}\ket{\Psi^+}_{AB}$.
To see why, we apply the uniqueness of purifications, which says that any two states $\ket{\psi}_{AB_1}$, $\ket{\psi}_{AB_2}$ with the same reduced density matrix on $A$ are related by an isometry mapping $B_1\rightarrow B_2$, where we take $d_{B_1}\leq d_{B_2}$ without loss of generality. 

We quantify the distance between quantum states with the one-norm distance, 
\begin{align}
    \Vert\rho-\sigma\Vert_1 = \tr|\rho-\sigma| \: .
\end{align}
Note that $\Vert\rho-\sigma\Vert_1/2$ is the trace distance. 
We quantify the distance between quantum channels using the diamond norm distance, defined as follows.  
\begin{definition} Let $\mathbfcal{N}_{B\rightarrow C}, \mathbfcal{M}_{B\rightarrow C}: \mathcal{L}(\mathcal{H}_B)\rightarrow \mathcal{L}(\mathcal{H}_C)$ be quantum channels. 
The \textbf{diamond norm distance} is defined by 
\begin{align}
    \Vert\mathbfcal{N}_{B\rightarrow C}-\mathbfcal{M}_{B\rightarrow C}\Vert_\diamond = \sup_{d} \max_{\Psi_{A_dB}}\Vert\mathbfcal{N}_{B\rightarrow C}(\Psi_{A_dB}) - \mathbfcal{M}_{B\rightarrow C}(\Psi_{A_dB})\Vert_1
\end{align}
where $\mathcal{H}_{A_d}$ is a $d$-dimensional Hilbert space. 
\end{definition}

We define the fidelity of quantum states by
\begin{align}
    F(\rho,\sigma)=\Vert \sqrt{\rho}\sqrt{\sigma}\Vert^2_1 \: .
\end{align}
This is related to the trace distance by the Fuchs--Van de Graaf inequalities, 
\begin{align}\label{eq:FVdG}
    1-\sqrt{F(\rho,\sigma)}\leq \frac{1}{2}\Vert \rho-\sigma \Vert_1 \leq \sqrt{1-F(\rho,\sigma)} \: .
\end{align}

\subsection{The Choi problem}

Given an isometry $V_{R'\rightarrow R}$ we define the Choi state of $V_{R'\rightarrow R}$ to be
\begin{align}
    \ket{\Psi^V}_{LR}= \mathcal{I}_L\otimes V_{R'\rightarrow R} \ket{\Psi^+}_{LR'} \: .
\end{align}
The Choi state uniquely fixes the unitary $V_{R'\rightarrow R}$.
That is, if $\mathcal{I}_L\otimes V_{R'\rightarrow R} \ket{\Psi^+}_{LR'}=\mathcal{I}_L\otimes W_{R'\rightarrow R} \ket{\Psi^+}_{LR'}$, then $V_{R'\rightarrow R}=W_{R'\rightarrow R}$. 
We are interested in two complexities relevant to Choi states. 
\begin{itemize}
    \item First, we are interested in the complexity of preparing the state $| \Psi^V \rangle_{LR}$ from the $| \Psi^+ \rangle_{LR'}$ state, while being free to apply gates to both $\mathcal{H}_L$ and $\mathcal{H}_{R'}\otimes \mathcal{H}_A$ for $A$ an ancilla system (including gates that span the two). We will refer to this as simply the complexity of $| \Psi^V \rangle$, leaving the specification that we can act on both $\mathcal{H}_L$ and $\mathcal{H}_{R'}$ implicit. This is also called the \emph{unrestricted complexity} in \cite{brown2020python}.
    \item Second, we are interested in the complexity of applying $V_{R\rightarrow R'}$. Because $| \Psi^V \rangle_{LR}$ uniquely fixes $V$, this is equivalent to the complexity of preparing $| \Psi^V \rangle_{LR}$ from $| \Psi^+ \rangle_{LR'}$ while only acting on $R'$. This is also called the \emph{restricted complexity} in \cite{brown2020python}. 
\end{itemize}

It is immediate that the complexity of $| \Psi^V \rangle$ is not larger than the complexity of $V$; in other words, the unrestricted complexity is not larger than the restricted complexity. 
It is strongly believed however that there exist instances where the complexity of $V$ is much larger than the complexity of $| \Psi^V \rangle$. 
One line of evidence for this is that Choi states with this property can be constructed assuming the existence of permutations that are easy to implement, but hard to invert on a quantum computer \cite{aaronson2016complexity}. 
We review this construction in section \ref{sec:onewaypermutations}. 
The existence of such one-way permutations is a standard assumption in cryptography. 

We formalize the assumption that there are Choi states that are efficiently preparable even while the unitary is high complexity as follows. 

\begin{definition}[Hard Choi family]\label{def:Choi_fam}
    A family of efficiently preparable pure states $\{| \psi_{\lambda} \rangle_{LR}\}_{\lambda}$ with $|L| = |R| = r(\lambda)$ is a \emph{hard Choi family} if there exist isometries $(V_{\lambda})_{R'\rightarrow R}$ on $R'$, a polynomial $p \geq 1$, and a negligible function $\epsilon$ such that
    \begin{equation}
        D \left( \psi_{\lambda}  \: , \: (\mathcal{I}_{L}\otimes V_{\lambda} ) | \Phi_{r(\lambda)} \rangle \langle \Phi_{r(\lambda)} | (\mathcal{I}_{L}\otimes V_{\lambda}^{\dagger} ) \right) \leq \epsilon(\lambda) \: 
    \end{equation}
    but every efficient family of channels $\mathcal{T}_{\lambda} : R' \rightarrow R$ satisfies
    \begin{equation}
        \bra{\psi_{\lambda}}( \mathcal{I}_{R}\otimes \mathcal{T}_{\lambda}) (|\Phi_{r(\lambda)} \rangle \langle \Phi_{r(\lambda)}|)\ket{\psi_{\lambda}}_{LR} \leq 1 - \frac{1}{p(\lambda)} \: . 
    \end{equation}
\end{definition}

We can then state the following cryptographic assumption. 

\begin{assumption}[Choi hardness]\label{assump:choi}
    A hard Choi family exists.
\end{assumption}
In this work we are mostly interested in placing constraints on which classes of states could possibly host a hard Choi family, by finding novel algorithms for implementing Choi unitaries based on the structure of the corresponding Choi state. 

\section{Magic-based upper bound on Choi complexity} \label{sec:magic}

In this section we present our magic-based upper bound on the complexity of a Choi isometry, as well as one simple application. 
In this section, we assume that the isometry is in fact a unitary: this simplifies the details of the proof considerably, but doesn't remove any key ideas. 
The more general isometric case is handled in appendix \ref{sec:extension}. 
Thus in this section we deal with Choi states $| \Psi^V \rangle_{LR}=I\otimes V_R |\Psi^+ \rangle_{LR}$ with $n_L=n_R$, and upper bound the complexity of $V_R$ given the magic in $| \Psi^V \rangle$. 
In the appendix we consider states $| \Psi^V \rangle_{LR}=I\otimes V_{R'\rightarrow R} | \Psi^+ \rangle_{LR'}$ and bound the complexity of the isometry $V_{R'\rightarrow R}$.  

\subsection{Magic based upper bound on the Choi problem}

We first briefly introduce the stabilizer formalism; see e.g.\ \cite{Gottesman:1997zz, nielsen2000quantum} for a more complete review.
The single qubit Pauli operators are labelled $I,X,Y,Z$.
The single qubit Pauli group $\mathcal{P}_1$ is defined as the group generated by these four Pauli operators, along with the phase $iI$. 
The $n$-qubit Pauli group consists of all $n$-fold tensor product of elements of $\mathcal{P}_1$, 
That is, 
\begin{align}
    \mathcal{P}_n = \{\, \omega\, P_1 \otimes P_2 \otimes \cdots \otimes P_n \;:\; \omega \in \{\pm1,\pm i\},\ P_j \in \{I,X,Y,Z\} \,\} \: .
\end{align}
In the stabilizer formalism, states are specified via a set of Pauli operators which \emph{stabilize} them. 
We say that the Pauli string $P$ stabilizes state $\ket{\psi}$ if $P\ket{\psi}=\ket{\psi}$. 
One can check that the set of such Paulis forms a group, which will also be a subgroup of the full $n$ qubit Pauli group. 
Further, all the subgroups of $\mathcal{P}_n$ have size $2^k$ for integer $k$, in which case they are also generated by $k$ elements. 
A stabilizer state is a state that is uniquely specified by its stabilizers, which occurs when $k=n$.  

For more general quantum states, we will be interested in capturing how many Pauli strings stabilize them. 
We recall the following definition. 
\begin{definition}[Stabilizer subgroup] Consider a state $\ket{\psi}$. We define the stabilizer subgroup of $\ket{\psi}$, call it $G(\psi)$, as 
\begin{align}
    G(\psi)=\{P\in \mathcal{P}_n:P\ket{\psi}=\ket{\psi}\} \: .
\end{align}
\end{definition}
Notice that since this is a subgroup of $\mathcal{P}_n$, it satisfies $|G(\psi)|=2^k$ for a non-negative integer $k$. 
We call $k$ the \textbf{stabilizer dimension} of $\ket{\psi}$. 
We noted that when $k=n$, $\psi$ is a stabilizer state; the deviation $n-k$ then captures in a certain sense how far from being a stabilizer state $\psi$ is. 
The value $n-k$ is also called the \textbf{stabilizer nullity} of $\psi$ \cite{beverland2020lower}, labelled $\nu(\psi)$, so that $\nu(\psi):=n-\log|G(\psi)|$.

Clifford unitaries are those that take stabilizer states to stabilizer states. 
Equivalently, Clifford unitaries conjugate Pauli strings to Pauli strings. 
For non-Clifford unitaries, one notion of how far a unitary is from being Clifford tracks the number of Pauli strings which the unitary conjugates to other Pauli strings, that is, the number of Pauli strings on which the unitary acts like a Clifford. 
This leads us to the next definition. 

\begin{definition}[Unitary stabilizer subgroup] Consider a unitary $V_{A}$ acting on an $n$ qubit Hilbert space $\mathcal{H}_A$. The unitary stabilizer subgroup $G(V)$ is defined by
    \begin{align}
        G(V)=\{P\in \mathcal{P}_{n}: VPV^\dagger \in \mathcal{P}_
        {n}\}.
    \end{align}
\end{definition}
Again, since this is a subgroup of $\mathcal{P}_n$, it has $|G(V)|=2^k$ for a non-negative integer $k$. 
Note that $k\leq 2n$.
We call $k$ the \textbf{stabilizer dimension} of $V$.
Similarly to the case of states, we define the \textbf{stabilizer nullity} of a unitary $V$ by $\nu(V):=2n-\log |G(V)|$.

The stabilizer dimension of a unitary and its corresponding Choi state are related as follows. 
\begin{lemma}\label{lemma:choistabdim}
    Given a unitary $V_{R}$, the stabilizer dimension of the Choi state of $V$ is equal to the stabilizer dimension of $V$: $|G(\Psi^V)|= |G(V)|$. Consequently, the stabilizer nullities are also equal, $\nu(\Psi^V)=\nu(V)$. 
\end{lemma}
\begin{proof}
Let $P_L\otimes Q_R$ be a Pauli string which stabilizes the Choi state, 
\begin{align}
    (P_L\otimes Q_R)\ket{\Psi^V}_{LR} = \ket{\Psi^V}_{LR} \: .
\end{align}
Using that $|\Psi^V \rangle =\id_L\otimes V_{R}\ket{\Psi^+}_{LR}$, we have
\begin{align}
    (P_L\otimes Q_RV_{R})\ket{\Psi^+}_{LR} = (\id_L\otimes V_{R})\ket{\Psi^+}_{LR} \: ,
\end{align}
and, using the transpose trick, this is
\begin{align}
    (\id_L\otimes Q_RV_{R}P^T_{R})\ket{\Psi^+}_{LR} = (\id_L\otimes V_{R})\ket{\Psi^+}_{LR}. 
\end{align}
Now using that the Choi state uniquely fixes the operator, we get that $Q_RV_{R}P^T_{R}=V_{R}$.
Further the mapping $(P,Q)\rightarrow (P^T, Q^{\dagger})$ is one-to-one, so each distinct stabilizer of $|\Psi^V \rangle$ gives a distinct stabilizer of $V$, and hence $|G(\Psi^V)|\leq |G(V)|$. 

A similar proof shows that $|G(\Psi^V)|\geq |G(V)|$. Suppose that $VPV^\dagger = Q^{\dagger}$. 
Then 
\begin{align}
    P^T_L\otimes Q_R\ket{\Psi^V}_{LR} &= P^T_L\otimes Q_RV_R\ket{\Psi^+}_{LR} \nonumber \\
    &=\mathcal{I}_L\otimes Q_RV_RP_R\ket{\Psi^+}_{LR} \nonumber \\ 
    &= \mathcal{I}_L\otimes Q_R(V_RP_RV_R^\dagger)V\ket{\Psi^+}_{LR} \nonumber \\ 
    &= \mathcal{I}_L\otimes V_R\ket{\Psi^+}_{LR} \nonumber \\
    &= \ket{\Psi^V}_{LR} \: .
\end{align}
Thus if $(P,Q)$ is in the stabilizer group of $V$, then $(P^T,Q^{\dagger})$ is the stabilizer group of $| \Psi^V \rangle$. Again since $(P,Q)\rightarrow (P^T,Q^{\dagger})$ is one-to-one, we get that $|G(\Psi^V)|\geq |G(V)|$, which completes the proof. 

To see that the stabilizer nullities are the same, recall that $| \Psi^V \rangle$ is a $2n$ qubit state, so $\nu(\Psi^V)=2n-\log|G(\Psi^V)|$, and then using that $|G(\Psi^V)|=|G(V)|$ we have that this is the same as $\nu(V)=2n-\log|G(V)|$. 
\end{proof}

The stabilizer nullity should be understood as a quantification of the magic in a state or unitary. 
In particular, the nullity is non-increasing under the action of stabilizer operations \cite{beverland2020lower}. 
The stabilizer nullity of a quantum state can be related to other notions of magic in the state, including the number of $T$ gates needed to prepare it. 
To see this, we recall the following well-known fact. 
\begin{lemma}\label{lemma:Tcountandstabdim}
    A state on $\ell$ qubits prepared from the state $|0^{\ell} \rangle$ (or any other stabilizer state) by a Clifford+$T$ circuit with $T$-count at most $\nu$ has at least $2^{\ell-\nu}$ Pauli stabilizers; equivalently it has stabilizer nullity at most $\nu$.  
\end{lemma}
\begin{proof}
    We give an inductive argument. First suppose we have a state $\ket{\psi}$ with at most $k$ stabilizers, meaning the stabilizer group
    \begin{align}
        G(\psi)=\{P\in P_\ell: P\ket{\psi}=\ket{\psi}\}
    \end{align}
    has at most $k$ elements, $|G(\psi)|\geq k$.

    Now we apply a single $T$ gate to the $i^{\text{th}}$ qubit and would like to understand what happens to the size of the stabilizer group. 
    Call this new state $\psi'$. 
    We consider the map $\varphi:G(\psi)\rightarrow \{-1,+1\}$ defined by sending $P\in S(\psi)$ to $-1$ if it anti-commutes with $Z_i$, and to $+1$ if it commutes. 
    It is straightforward to see that this is a homomorphism, so that $|G(\psi)|=|\ker(\varphi)|\cdot |\text{Im}(\varphi)|$. 
    Since the image is of dimension at most 2, we get 
    \begin{align}
        |G(\psi)| / 2\leq |\ker(\varphi)| \: .
    \end{align}
    But now notice that $\ker (\varphi)$ contains only Pauli strings with a $Z$ or $I$ on the $i^{\text{th}}$ qubit, so that $\ker(\varphi) \subseteq G(\psi')$, and then $|\ker (\varphi)|\leq |G(\psi')|$. 
    Combining this with the above expression, we get
    \begin{align}
        |G(\psi)|/2\leq |G(\psi')| \: ,
    \end{align}
    so that the $T$ gate, at worst, reduces the size of the stabilizer group by $1/2$. 
    Meanwhile, the Clifford layers will not change the size of the stabilizer group. 
    Thus if we start with the all $\ket{0}$ state, which has $2^{\ell}$ stabilizers, a Clifford+$T$ circuit with $T$-count $\nu$ will prepare a state with at least $2^{\ell-\nu}$ stabilizers, as claimed. 
\end{proof}

Combining the above lemma with the fact that $|G(\Psi^V)|= |G(V)|$, we have that if a Choi state on $2n$ qubits can be prepared with $\nu$ $T$ gates, then $|G(V)|\geq 2^{2n-\nu}$.
In other words, low-magic Choi states (quantified by the stabilizer nullity or $T$-count) implies large stabilizer dimension for the corresponding unitary. 
Ultimately, we would like to argue that the unitary $V$ has low circuit complexity. 
To connect the stabilizer dimension of the unitary and its circuit complexity, we will need a useful fact about the structure of unitaries with large stabilizer dimension.
A very similar statement to what we need is proven in \cite{leone2024learning}; our contribution is only to observe that their proof remains valid when replacing the $T$-count $\nu$ with the nullity, which is in general larger. 
Below we repeat their proof for convenience and to clarify that it holds when working with the nullity. 

Before doing so, we introduce a canonical form for a set of generators of a Pauli subgroup. 
For a given set of generators $\langle g_1,...,g_k \rangle$, we can always find a new set such that each generator only anticommutes with a single other generator.
To do this, we pick an anticommuting pair $(g_a,g_b)$. 
For every over generator $g_c$, replace it with $g_c\rightarrow g_c'=g_c g_a^{x} g_b^y$ with $x,y\in\{0,1\}$. 
We can choose $x,y$ such that $g_c'$ commutes with $g_a$ and $g_b$: Set $a=1$ iff $g_c$ anticommutes with $g_a$, and $b=1$ iff $g_c$ anticommutes with $g_c$. 
Now, $g_a,g_b$ anticommute with one another but commute with every other generator. 
Repeat this by picking another pair of anticommuting generators, until each generator only anticommutes with one other generator. 

We can now state the following lemma. 
\begin{lemma}\label{lemma:diagonalizerClifford}
    Let $G$ be a subgroup of $\mathcal{P}_n$. Then for any set of independent generators $\langle g_1,...,g_k \rangle$ of $G$ which are in canonical form, there exists a Clifford unitary $D$ where $Dg_i D^\dagger$ are all distinct single qubit Pauli operators.
\end{lemma}
Since conjugation by a Clifford will preserve the commutation relations, we can see that anti-commuting pairs of generators are mapped to $X$ and $Z$ Pauli operators\footnote{In fact they could initially be any anticommuting pair, e.g. $X$ and $Y$, but further slight modifications of the Clifford can always bring these to $X$-$Z$ pairs.} on the same qubit, while generators that commute with all others are mapped to a Pauli on their own qubit. 

With this lemma in hand, we can repeat the proof of the following compression theorem, and extend it to stabilizer dimension rather than $T$-count.

\begin{theorem}[T-compression \cite{leone2024learning}]\label{thm:Tcompression}  Let $V_\nu$ be an $n$-qubit unitary with nullity $\nu$, i.e. a unitary which maps at least $2^{2n-\nu}$ Paulis to other Paulis.
Then there exists an integer $s \geq n-\nu$, a subset $K$ of $s$ qubits, and Clifford operations $C, D$ that allows the following decomposition for $V_\nu$,
\begin{align}
    V_\nu = C D^{\dagger} (\mathcal{I}_K\otimes u_{\bar{K}})D
\end{align}
for some unitary operator $u$ acting on subsystem $\bar{K}$ consisting of at most $(n-s)\leq \nu$ qubits.
\end{theorem}
\begin{proof}
Consider $V_\nu$ and the subgroup $G(V_\nu)$ of Paulis that are conjugates to other Paulis by $V_\nu$. 
We will pick a Clifford matrix $C$ which acts on $G(V_\nu)$ in the same way as $V_\nu$. 
Then we can see that for all $P\in G(V_\nu)$, 
\begin{align}
    C^\dagger (V_\nu PV_\nu^\dagger) C = C^\dagger (CPC^\dagger) C = P
\end{align}
so that, defining $W=C^\dagger V_\nu$,
\begin{align}
    \forall P\in G(V_\nu), \qquad WP = PW \: .
\end{align}
That is, $W$ commutes with everything in the subgroup. 
The idea will be to make a transformation so that this subgroup acts on a factor, which will force $W$ to be the identity on that factor. 

By \cref{lemma:diagonalizerClifford}, there is a Clifford unitary $D$ that maps the generators of $G(V_\nu)$, call them $g_i$ to single qubit Paulis.
We have that $|G(V_\nu)|=2^{2n-\nu}$, so that there are $2n-\nu$ such generators. 
Notice that if $2n-\nu>n$, then some generators need to map to the same qubit, so we get both an $X$ and $Z$ on that qubit and we get the full Pauli group on that qubit. 
We will call the number of qubits where we get two generators $s$, which we can see satisfies 
\begin{align}
    s\geq n-\nu \: .
\end{align}
Now define $W'=DWD^\dagger$, and consider the Paulis $P=DQD^\dagger$ where $Q\in G(V_\nu)$. 
Then we have again that $W'P=PW'$, and choosing $P$ to be the generators for any of the $s$ qubits where we have both an $X$ and $Z$ operator, we know $W'$ must be the identity on that qubit. 
Thus we have
\begin{align}
    W'=\mathcal{I}_{K}\otimes u_{\bar{K}}.
\end{align}
Unpacking the definition of $W'$, this is
\begin{align}
    DC^\dagger V_\nu D^\dagger =\mathcal{I}_{K}\otimes u_{\bar{K}}
\end{align}
as claimed. 
\end{proof}

Now we are ready to prove the following theorem.
\begin{theorem}\label{thm:nullityandunitarycomplexity}
    Suppose that the Choi state of unitary $V$, $| \Psi^V \rangle_{LR}=\mathcal{I}_L\otimes V_{R}\ket{\Psi^+}_{LR}$ has stabilizer nullity at most $\nu$, which follows in particular if it can be prepared using a Clifford+$T$ circuit with $T$-count $t\leq \nu$. 
    Then, implementing $V$ to within diamond norm error $\epsilon$ has complexity at most $O\left(\frac{n^2}{\log n}\right)+O\left(4^\nu\nu \log^c(1/\epsilon)\right)$, with $c$ a constant.
\end{theorem}
\begin{proof} 
By \cref{lemma:choistabdim}, we have that $V$ has nullity equal to that of $|\Psi^V \rangle$, and hence also has nullity at most $\nu$, or equivalently stabilizer dimension at least $2^{2n-\nu}$.
Using the compression theorem (\cref{thm:Tcompression}), we can then write
\begin{align}
    V_{R} = C D^{\dagger} (\mathcal{I}_K\otimes u_{\bar{K}})D
\end{align}
for some Cliffords $C, D$, where $n_{\bar{K}}\leq \nu$.
A Clifford on $n$ qubits has complexity at most $O\left(\frac{n^2}{\log n}\right)$ \cite{aaronson2004improved}. 
An arbitrary unitary on $\nu$ qubits can be implemented exactly with $O(4^\nu)$ CNOT gates plus at most $O(4^\nu)$ arbitrary single qubit gates \cite{shende2005synthesis}.
To achieve an overall error of at most $\epsilon$, we should implement each single qubit gate with precision $\delta=\epsilon 4^{-\nu}$. 
By Solovay-Kitaev (see e.g. the review \cite{Dawson:2005blj}), this can be done with $O(\log(1/\delta))=O(\nu\log^c(1/\epsilon))$ Clifford+$T$ gates for constant $c$, so the total complexity of $u_{\bar{K}}$ is at worst $O(4^{\nu}\cdot \nu\cdot \log^c(1/\epsilon))$. 
The total complexity of $V$ is then the sum of the Clifford and non-Clifford parts, giving the claimed bound.
\end{proof}

\subsection{A magic lower bound on one-way permutations}\label{sec:onewaypermutations}

In the standard setting of cryptography, polynomial-time computations are used by honest players, and it is required that an adversary must use super-polynomial time to break security. 
An interesting line of work (see e.g. \cite{applebaum2013cryptography}) asks if the gap between the honest and dishonest players can be made even more extreme. 
For instance, could the honest player use only constant depth circuits, while the dishonest player still needs exponential time? 
Our result gives an intriguing consequence in this spirit; we show that computing one-way permutations (as an honest party would do) requires a circuit with super-logarithmic $T$-count, if we require that anyone trying to invert the permutation (as a dishonest party would do) should need exponential time.
Before stating and proving this result, we first define a one-way permutation.

\begin{definition}[One-way permutations]
    A family of one-to-one functions $\{f_n\}$, $f_n:\{0,1\}^n\rightarrow \{0,1\}^n$ is said to be a one-way permutation if $f_n(x)=y$ can be computed with a poly-time algorithm, but given $y$ any poly-time algorithm $\mathcal{A}$ satisfies
    \begin{align}
        \Pr[\mathcal{A}(y)=x]\leq \textnormal{negl}(n) \: ,
    \end{align}
    where the probability is over inputs $y$ and any randomness used in $\mathcal{A}$.
\end{definition}

It may sound a bit surprising that such functions could exist, but a candidate construction is as follows. 
Let $G$ be a cyclic group with elements $\{ g_{k} \}$, and let $\sigma$ be a permutation on this group defined by $\sigma(g_{k})=g^k$ for any (non-identity) element $g$. 
This is clearly easy to compute, but is thought to be hard to invert for many groups. 
In particular this is the modular logarithm problem, which is a standard cryptographically hard problem. 

The $T$-count lower bound on one-way permutations is a straightforward consequence of the following lemma combined with our magic upper bound for the Choi problem.
The lemma is proved by Aaronson in \cite{aaronson2016complexity}. 
We reproduce the proof sketch for convenience. 

\begin{lemma}
The existence of one-way permutations implies Choi hardness. 
\end{lemma}

\begin{proof}
Let $\sigma$ be a permutation, which is easy to apply but difficult to invert. 
Define the state
\begin{align}
    \ket{\Psi}=\frac{1}{\sqrt{d}}\sum_x \ket{x}_A\ket{\sigma(x)}_B \: .
\end{align}
If we can act on $AB$, then we can prepare this state by preparing $\sum_x \ket{x}\ket{0}$, and then computing $\sigma(x)$ into the second register. 

But now suppose we want to prepare this state by acting on $B$ alone, starting from $\sum_x \ket{x}\ket{x}$. 
Then we need to apply the unitary
\begin{align}
    V=\sum_x \ketbra{\sigma(x)}{x}_B \: ,
\end{align}
which has
\begin{align}
    V^\dagger = \sum_x \ketbra{x}{\sigma(x)}_B = \sum_{x} \ketbra{\sigma^{-1}(x)}{x} \: .
\end{align}
But $V^\dagger$ is not much harder than $V$, so this also implies that we can compute $\sigma^{-1}(x)$, so $V$ is hard if the 1-way permutation is (quantumly) secure. 
\end{proof}

We should dwell a bit on why the first preparation circuit did not imply the ability to invert $\sigma$. 
The map
\begin{align}
    \ket{x}\ket{y}\rightarrow \ket{x}\ket{y+\sigma(x)}
\end{align}
is inverted by
\begin{align}
    \ket{x}\ket{y}\rightarrow \ket{x}\ket{y-\sigma(x)}
\end{align}
which again only involves computing $\sigma(x)$, never $\sigma^{-1}(x)$. 

This result then implies the following corollary, which follows because any Choi state prepared using $O(\log (n))$ $T$ gates corresponds to a Choi unitary that can be implemented in $\text{poly}(n)$ time. 
\begin{corollary}
    If $\{f_n\}$ is a one-way permutation, then any Clifford+$T$ circuit that computes $\{f_n\}$ must use $\omega(\log n)$ $T$ gates. 
\end{corollary}

\section{The Choi problem and scrambled black hole decoding}

\begin{figure*}
    \centering
    \begin{subfigure}{0.45\textwidth}
    \centering
        \begin{tikzpicture}[scale=0.75]
        \draw[thick] (0,0) -- (0,2) -- (4,2) -- (4,0) -- (0,0);

        \draw[thick] (1,0) -- (1,-1);
        \draw[thick] (1,-2) -- (1.75,-1) -- (0.25,-1) -- (1,-2);
        \node at (1,-1.4) {$0$};

        \draw[thick] (3,-1) -- (3,0);
        \draw[thick] (3,-2) -- (3.75,-1) -- (2.25,-1) -- (3,-2);
        \node at (3,-1.4) {$0$};
        \node at (2,1) {$U$};
        
        \draw[thick] (2,2) -- (2,3);
        \node[above] at (2,3) {$H$};

        \draw[thick] (1,2) -- (1,3);
        \node[above] at (1,3) {$B$};

        \draw[thick] (3,2) to [out=90,in=-90] (5,3);
        \node[above] at (5,3) {$R$};
        
    \end{tikzpicture}
    \caption{}\label{fig:BHdecoder}
    \end{subfigure}
    \hfill
    \begin{subfigure}{0.45\textwidth}
    \centering
        \begin{tikzpicture}[scale=0.75]
        \draw[thick] (0,0) -- (0,2) -- (4,2) -- (4,0) -- (0,0);
        \draw[thick] (-3,0) to [out=-90,in=-90] (1,0);
        \node[above] at (-3,0) {$B$};

        \node at (2,1) {$V$};

        \draw[thick] (3,0) to [out=-90,in=-90] (7,0);
        \node[above] at (7,0) {$Y$};

        \draw[thick] (1,2) -- (1,3);
        \node[above] at (1,3) {$H$};

        \draw[thick] (3,2) to [out=90,in=-90] (5,3);
        \node[above] at (5,3) {$X$};
        
    \end{tikzpicture}
    \caption{}
    \label{fig:haydenpreskill}
    \end{subfigure}
    \caption{(a) Dynamical picture of a black hole evaporating. $U$ represents the black hole dynamics. $R$ is the radiation system available to the decoder. The decoder will try to recover maximal entanglement with $B$, which consists of a single qubit. (b) The Hayden-Preskill circuit. System $R$ has been divided into $X, Y$ such that $HX:BY$ is maximally entangled. Since any maximally entangled state can be expressed by having a unitary act on one end of the maximally entangled state, a unitary $V$ exists which expresses the black hole state in this form. The complexity of $V$ is no longer directly tied to the black hole dynamics and may be large.} 
    \label{fig:BHmodels}
\end{figure*}
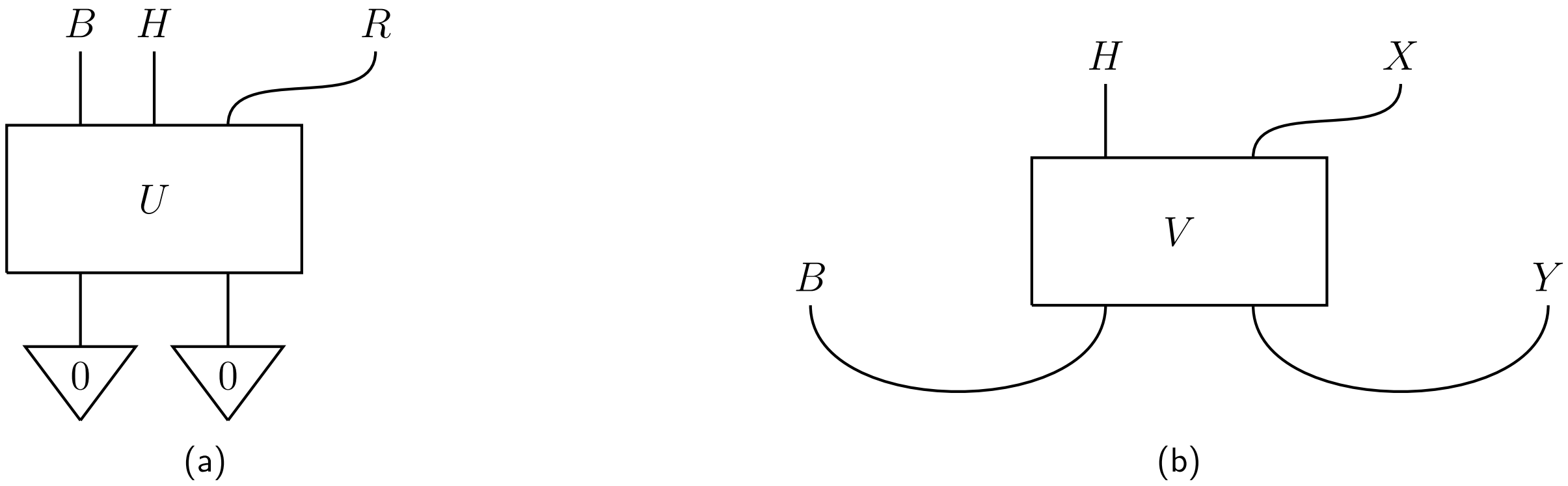

A key problem in quantum complexity which is relevant to quantum gravity is the \emph{black hole decoding} problem \cite{harlow2013quantum}. 
To describe this problem, consider the following simple model for black hole evaporation and recovery. 
The black hole is in an $n$ qubit state $\ket{\psi} = U \ket{0}$, with $U$ a unitary of $\text{poly}(n)$ complexity.
Some of the qubits, label them $R$, escape and are collected by Alice.
Alice tries to recover a qubit which is maximally entangled with a subsystem of the black hole, labelled $B$.
A circuit description of this setting is shown in \cref{fig:BHdecoder}.
Note that in this picture, $U$ can be thought of as modelling the dynamics of the black hole, and hence should be low-complexity. 
We are interested in understanding how hard it is to recover the entanglement with $B$ from the escaped radiation system $R$. 

The black hole decoding problem can be formalized as follows.\footnote{Our definition follows \cite{brakerski2023black}, but makes some simplifications, as the full details there are not needed in our discussion.}

\begin{definition}[Black hole decoding] Let $| \psi \rangle_{BHR}$ be a pure state, with $B$ a single qubit. 
A radiation decoder is a quantum channel $\mathcal{D}_{R\rightarrow B'}$ where $B'$ is a single qubit.
For $\epsilon\in[0,1]$ we say that $D$ is an $\epsilon$-decoder (against $\ket{\psi}$) if 
\begin{align}
    \bra{\Psi^+}_{BB'} \left[ \mathcal{D}_{R\rightarrow B'} \circ \tr_{H} \left( \ketbra{\psi}{\psi}_{BHR} \right) \right] \ket{\Psi^+}_{BB'} \geq \epsilon \: .
\end{align}
\end{definition}

\noindent When we say that there should exist a hard instance of the black hole decoding problem, we more precisely mean the following. 

\begin{assumption}[Black hole decoding hardness]\label{assump:BHD}
There exists a family of pure states $\{\ket{\psi_\lambda}\}_\lambda$ on $n=r(\lambda)$ qubits, with $r$ a polynomial, which are efficient to prepare but such that every QPT $\epsilon$-decoder has $\epsilon = \textnormal{negl}(\lambda)$. 
\end{assumption}

\noindent This assumption was shown in \cite{brakerski2023black} to be equivalent to the existence of EFI pairs, a foundational assumption in quantum cryptography. 

In the context of modelling black holes, black hole states $\ket{\psi}_{BHR}$ are typically modelled as being \emph{scrambled} \cite{page1993information,page1993average,hayden2007black}, which means that for every subsystem $A$ with size less than half the total state, the reduced density matrix on $A$ is close to maximally mixed. 
This feature is a well-studied property of black holes, related to the fact that black hole dynamics is chaotic \cite{maldacena2016bound, shenker2014black}. 
Assuming a somewhat stronger version of the usual scrambling assumption, wherein the reduced state on half of the system has negligible distance from the maximally mixed state, will allow us to relate black hole decoding to the Choi problem, and hence also to the python's lunch.\footnote{Note that for Haar random states, subsystems of size half are $O(1)$ trace distance from maximally mixed states. If we take subsystems of size half minus $\omega(\log n)$ qubits, they are negligibly close to maximally mixed in the sense that we require.} 

\begin{definition}[Scrambled black hole decoding] Let $\ket{\psi}_{BHXY}$ be a pure state on $n=2r(\lambda)$ qubits, with $r(\lambda)$ a polynomial, and suppose that the number of qubits in each register satisfy
\begin{align}\label{eq:scrambledcondition1}
    |B|=1 \: , \quad |Y|=r(\lambda)-1 \: , \quad |H|+|X|=r(\lambda) \: ,
\end{align}
and that, for some negligible $\epsilon(\lambda)$, 
\begin{align}\label{eq:scrambledcondition2}
    I(B:XY)\geq 2-\epsilon(\lambda) \: , \quad \Vert \psi_{HX}-\pi_{HX}\Vert_1\leq \epsilon(\lambda) \: ,
\end{align}
where $\pi$ denotes the maximally mixed state. 
A scrambled black hole decoder is a quantum channel $\mathcal{D}_{R\rightarrow B'}$ where $B'$ is a single qubit.
For $\epsilon\in[0,1]$ we say that $\mathcal{D}$ is an $\epsilon$-decoder (against $\ket{\psi}$) if 
\begin{align}
    \bra{\Psi^+}_{BB'} \left[ \mathcal{D}_{R\rightarrow B'} \circ \tr_{H} \left( \ketbra{\psi}{\psi}_{BHR} \right) \right] \ket{\Psi^+}_{BB'} \geq \epsilon \: .
\end{align}
\end{definition}

It is interesting to consider that scrambled black hole decoding, which is closer to being the physically relevant variant of the problem (if we suppose that realistic black hole formation should restrict the space of allowed instances to ``scrambled'' instances), may be a different problem than the black hole decoding studied in \cite{brakerski2022computational} and related to cryptography. 
In particular, there could exist hard black hole decoding instances even while there are no hard scrambled black hole decoding instances. 

We record the potentially stronger assumption of the existence of hard to decode, scrambled black hole instances next. 

\begin{assumption}[Scrambled black hole decoding hardness]\label{assump:SBHD}
There exists a family of pure states $\{\ket{\psi_\lambda}\}_\lambda$ on $n=2r(\lambda)$ qubits, with $r$ a polynomial, which are efficient to prepare and satisfy the conditions of equations \eqref{eq:scrambledcondition1}, \eqref{eq:scrambledcondition2}, but such that every QPT $\epsilon$-decoder has $\epsilon = \textnormal{negl}(\lambda)$. 
\end{assumption}

One point that we would like to emphasize in this section will be that a magic-based decoder works for scrambled black hole decoding, even while no such decoder is known without the guarantee of scrambling, suggesting that scrambling provides additional structure that can be exploited algorithmically to give efficient decoders in some cases.
This is similar to an effect seen in \cite{liu2026efficient}, where chaotic dynamics allows easier classical simulation algorithms. 
We will take up the study of the relationship between the above assumption, which in some ways more closely models the physical setting, and the standard cryptographic assumption in upcoming work \cite{bozanic2027scrambled}.

Once we are considering the scrambled black hole decoding problem, it is clear how this is related to the Choi problem. 
To see this, notice that since $\ket{\psi}_{BHXY}$ is maximally entangled across $HX:BY$, we can write it as a Choi state of a unitary $V$, 
\begin{align}
    \ket{\psi}_{BHXY} = V_{HX}\ket{\Psi^+}_{BYHX}.
\end{align}
This is shown in \cref{fig:haydenpreskill}; the quantum gravity reader will recognize this as the Hayden-Preskill circuit \cite{hayden2007black}. 
From this viewpoint we can see that the complexity of decoding a scrambled black hole is not larger than the complexity of the unitary $V$ which has the black hole state as its Choi state. 
This follows from the next theorem, proven by Kitaev and Yoshida \cite{yoshida2017efficient}.

\begin{theorem}\label{thm:KYdecoder}
    Consider a Hayden-Preskill circuit with encoder $V$, and where $B$ is information-theoretically possible to recover from $XY$. Then, there is a decoder with complexity $O(d_B\mathcal{C}(V))$.
\end{theorem}

Combined with our magic-based upper bound on the complexity of $V$, this leads to the following result about the complexity of scrambled black hole decoding. 

\begin{theorem}
    Consider a black hole state on $n$ qubits with stabilizer nullity at most $\nu$, so that it is stabilized by at least $2^{2n-\nu}$ Pauli's. Then the complexity of black hole decoding is at most $\mathcal{C}(V)\leq O\left(\frac{n^2}{\log n} \right) + O(\nu 4^\nu \log^c(1/\epsilon))$.
\end{theorem}
\begin{proof}
From \cref{thm:nullityandunitarycomplexity}, we can bound the complexity of the unitary $V$ appearing in the Hayden-Preskill problem in terms of the nullity of the black hole state.
In particular, if the state has nullity at most $\nu$, then $V$ has complexity 
\begin{align}
    \mathcal{C}(V)\leq O\left(\frac{n^2}{\log n} \right) + O(\nu 4^\nu \log^c(1/\epsilon)) \: .
\end{align}
From here, we use the Kitaev-Yoshida decoder (\cref{thm:KYdecoder}) to find that (since we take $d_B=2$), the complexity of black hole decoding is also upper bounded by $O\left(\frac{n^2}{\log n} \right) + O(\nu 4^\nu \log^c(1/\epsilon))$.
\end{proof}

As a consequence, we see that hard-to-decode scrambled black hole instances must have sufficiently high magic: too low of a nullity (which occurs for instance when the preparation circuit has low $T$-count) leads to an efficient decoder.

\section{The Choi problem and the Python's lunch} \label{sec:pl}

In section \ref{sec:magic}, we found that the complexity of a Choi unitary $V$ is upper bounded by the $T$-count of the two-sided circuit preparing $|\Psi^V\rangle$. 
Here, we revisit the relationship between the Choi problem and another key computation problem appearing in gravity, the python's lunch problem \cite{brown2020python}. 
As we review in subsection \ref{sec:pl_review}, the python's lunch decoder proposed by \cite{brown2020python} relates the complexity of the Choi unitary to the number of projections required in a tensor network representation of Choi state.
In subsection \ref{sec:pl_refol}, we recall a `refoliation' technique for relating the state preparation circuit complexity to the number of projections appearing in this tensor network. 
We study two generic refoliation approaches, which relate in a simple way to properties of the state preparation circuit. 
In section \ref{sec:finercostsaspects} we comment on some more fine grained aspects of these circuits that also effect the projective cost. 

\subsection{The python's lunch problem} \label{sec:pl_review}

\begin{figure}
    \centering
    \subfloat[\label{fig:withoutmatter}]{
    \begin{tikzpicture}[scale=0.8]
    \coordinate (A) at (-2.12, 2.12);
    \coordinate (B) at (-2.12,-2.12);

    \fill[blue, fill opacity=0.3]
        (A) to[out=-45,in=45] (B)
        arc[start angle=225, end angle=495, radius=3] -- cycle;

    \draw[thick] (0,0) circle (3);
    \draw[blue, thick] (A) to[out=-45,in=45] (B);

    \node[right] at (3,0) {$A$};
     \node[blue] at (-1.9,0) {$\gamma_{\text{RT}}$};
     \node at (0,0) {$\Sigma$};
    \end{tikzpicture}
    }
    \hspace{2.5cm}
    \centering
    \subfloat[\label{fig:withmatter}]{
    \begin{tikzpicture}[scale=0.8]
    \coordinate (A) at (-2.12, 2.12);
    \coordinate (B) at (-2.12,-2.12);
    \coordinate (C) at (1,0);

    \fill[blue, fill opacity=0.3]
        (A) to[out=-30,in=90] (C) to[out=-90,in=30] (B)
        arc[start angle=225, end angle=495, radius=3] -- cycle;

    \fill[red, fill opacity=0.3]
        (A) to[out=-30,in=90] (C) to[out=-90,in=30] (B)
        to[out=45,in=-45] (A) -- cycle;

    \draw[thick] (0,0) circle (3);
    \draw[blue, thick] (A) to[out=-45,in=45] (B);
    \draw[blue, dashed, thick] (A) to[out=-30,in=90] (C);
    \draw[blue, dashed, thick] (B) to[out=30,in=-90] (C);
    \draw[red] (A) -- (0,0) -- (B);
    \fill[black] (0,0) circle (1.5pt);

    \node[right] at (3,0) {$A$};

    \node[blue] at (-1.9,0) {$\gamma_{\text{RT}}$};
    \node[red!70!black] at (-0.1,0.75) {$\gamma_{\text{bulge}}$};
    \node[blue, right] at (1,0) {$\gamma_{\text{app}}$};
    \end{tikzpicture}
    }
    \caption{(a) Schematic illustration of a time slice of an asymptotically AdS spacetime. The RT surface corresponding to boundary subregion $A$ is denoted $\gamma_{\text{RT}}$, while the corresponding entanglement wedge is shaded blue. The entanglement wedge is the region for which bulk reconstruction on $A$ is information-theoretically possible. (b) Subdivison of the entanglement wedge according to the python's lunch proposal. The surfaces $\gamma_{\text{app}}$, $\gamma_{\text{bulge}}$ are also locally extremal, with $\gamma_{\text{app}}$ the outermost locally minimal surface, and $\gamma_{\text{bulge}}$ a maximinimax surface for the wedge bounded by $\gamma_{\text{app}}$ and $\gamma_{\text{RT}}$. The shaded red region is referred to as a \emph{python's lunch}, and it is conjectured to be the region for which bulk reconstruction is exponentially computationally complex in $1/G_{N}$.}
    \label{fig:RTandlunch}
\end{figure}
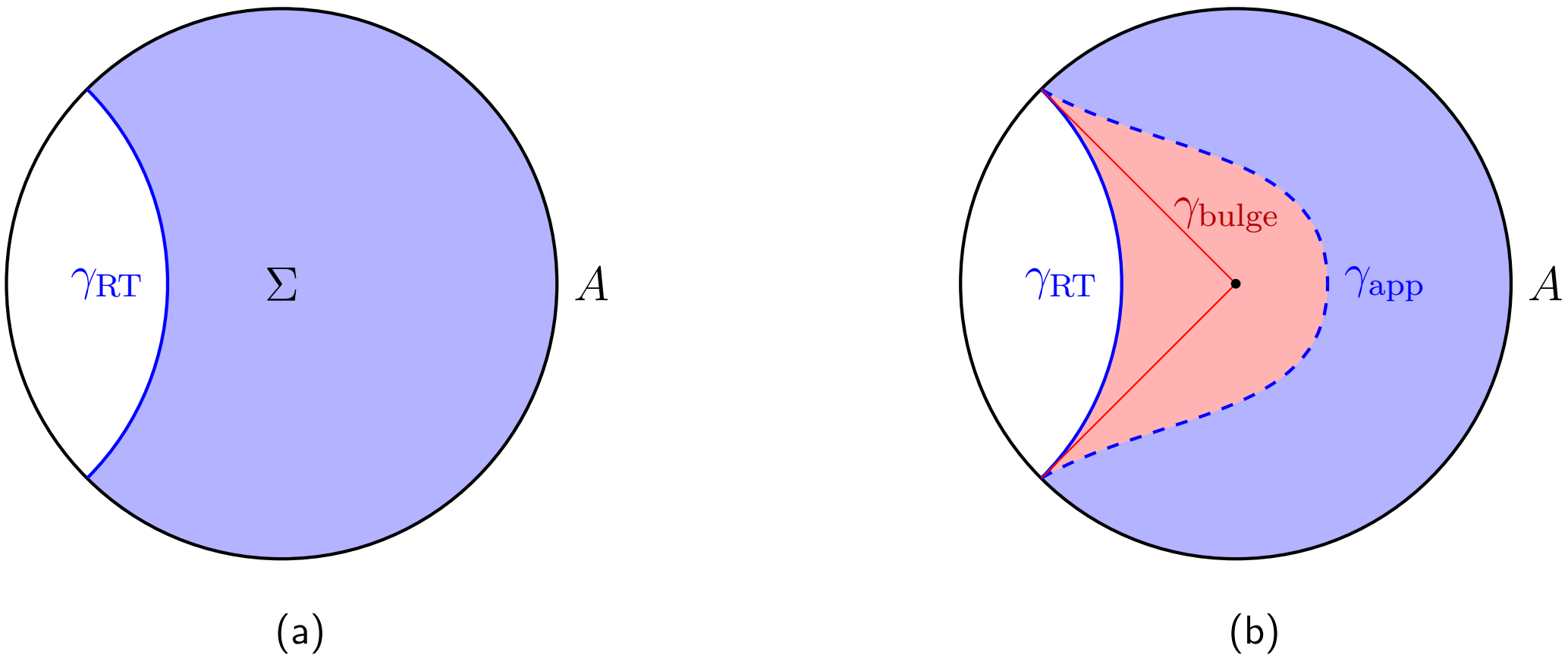

To understand the python's lunch problem, it is helpful to first return to the broader setting of AdS/CFT and the understanding of bulk-boundary subregion duality. 
In AdS/CFT, a theory involving gravity living in an asymptotically AdS spacetime is dual to a conformal field theory, which does not involve gravity, living in the boundary of the AdS space.
For simplicity, we focus on time-symmetric spacelike slices of AdS.\footnote{Since our aim here is only to motivate the problem for a reader not familiar with AdS/CFT, we are simplifying our geometrical discussion.} 
In that case, we draw a constant time surface of AdS space in \cref{fig:withoutmatter}; in the coordinates we choose, this surface looks like a disk. 
The CFT lives at the boundary of this disk. 
The entirety of the data describing the interior of the disk can be recovered from a description of the corresponding state of the CFT, which lives in the lower-dimensional boundary. 

Given a portion of the CFT, for instance an interval consisting of less than the full boundary, we can ask what portion of the bulk is determined. 
Answering this question turns out to be closely related to the problem of computing the von Neumann entropy of the boundary region. 
To calculate the entropy of $A$, we can use the Ryu-Takayanagi (RT) formula \cite{Ryu:2006bv, Hubeny:2007xt, Lewkowycz:2013nqa, Faulkner:2013ana, Engelhardt:2014gca}
\begin{align}\label{eq:RT}
    S(A) = \min_{\gamma \in \text{Hom}(A)} \frac{\text{Area}[\gamma]}{4G_N} \: .
\end{align}
Here the minimization is over all spacelike, codimension-2 surfaces $\gamma$ that are homologous to $A$; the surface which achieves the minimum in \eqref{eq:RT} is known as the RT surface $\gamma_{\text{RT}}$. 
We say that $\gamma$ is homologous to $A$ if there exists a codimension-1 surface $\Sigma [\gamma]$, called a homology slice, such that
\begin{align}
    \partial \Sigma[\gamma] = A \cup \gamma \: .
\end{align}
This is illustrated in \cref{fig:withoutmatter}. 

The region $\Sigma[\gamma_{\text{ext}}]$ is known as the entanglement wedge of $A$, which we denote $E_{A}$. 
Importantly, bulk operators in $E_{A}$ are exactly those operators that can be represented in the boundary as operators with support restricted to $A$ \cite{czech2012gravity, headrick2014causality,wall2014maximin,dong2016reconstruction,cotler2019entanglement}. 
Equivalently, the state on bulk degrees of freedom localized to $E_{A}$ can be recovered given access to $A$. 
More briefly, we say that $E_{A}$ is the bulk region that can be reconstructed from $A$.
This region $E_A$ is the answer to our earlier question about which portion of the bulk is fixed by a given boundary region. 

In the computational setting, we can ask which portion of the bulk spacetime can be reconstructed \emph{efficiently}, in the sense of requiring only polynomial complexity quantum operations (in $1/G_{N}$). 
The work \cite{brown2020python} proposed the following: if there is only a single local minimum in the minimization in the RT formula \eqref{eq:RT}, the full entanglement wedge can be efficiently reconstructed. 
If there is more than one locally minimal surface, only the portion of the bulk exterior to the most outward locally minimal surface will be easy to reconstruct. 
To go deeper into the bulk than the outmost minimal surface requires exponential complexity.

More specifically, suppose there exist two\footnote{For simplicity we don't consider the case with more than two locally minimal surfaces, but see \cite{Engelhardt:2021qjs, Engelhardt:2023bpv}.} minimal surfaces $\gamma_{\text{RT}}, \gamma_{\text{app}}$ which are spacelike separated from one another. 
An example geometry with these surfaces is shown in \cref{fig:withmatter}. 
We label these surfaces such that $\gamma_{\text{app}}$ is closer to the boundary and is called the \emph{appetizer} surface; $\gamma_{\text{RT}}$ is deeper into the bulk and is called the RT surface.
Between these surfaces, there will be another extremal surface which is locally maximal, in a sense that can be made precise. 
This third surface is called the bulge surface, $\gamma_{\text{bulge}}$. 
The region between the appetizer and the RT surface is known as the \emph{lunch}. 
Then the statement of \cite{brown2020python} is that the complexity of recovering quantum information from within the lunch is 
\begin{align}\label{eq:gravityPL}
    \mathcal{C} = \tilde{\Theta}\left( \exp\left({\frac{\text{Area}[\gamma_{\text{bulge}}]-\text{Area}[\gamma_{\text{app}}]}{8G_N}}\right)\right) \: ,
\end{align}
where the tilde connotes that we are dropping $\text{poly}(1/G_{N})$ prefactors. 

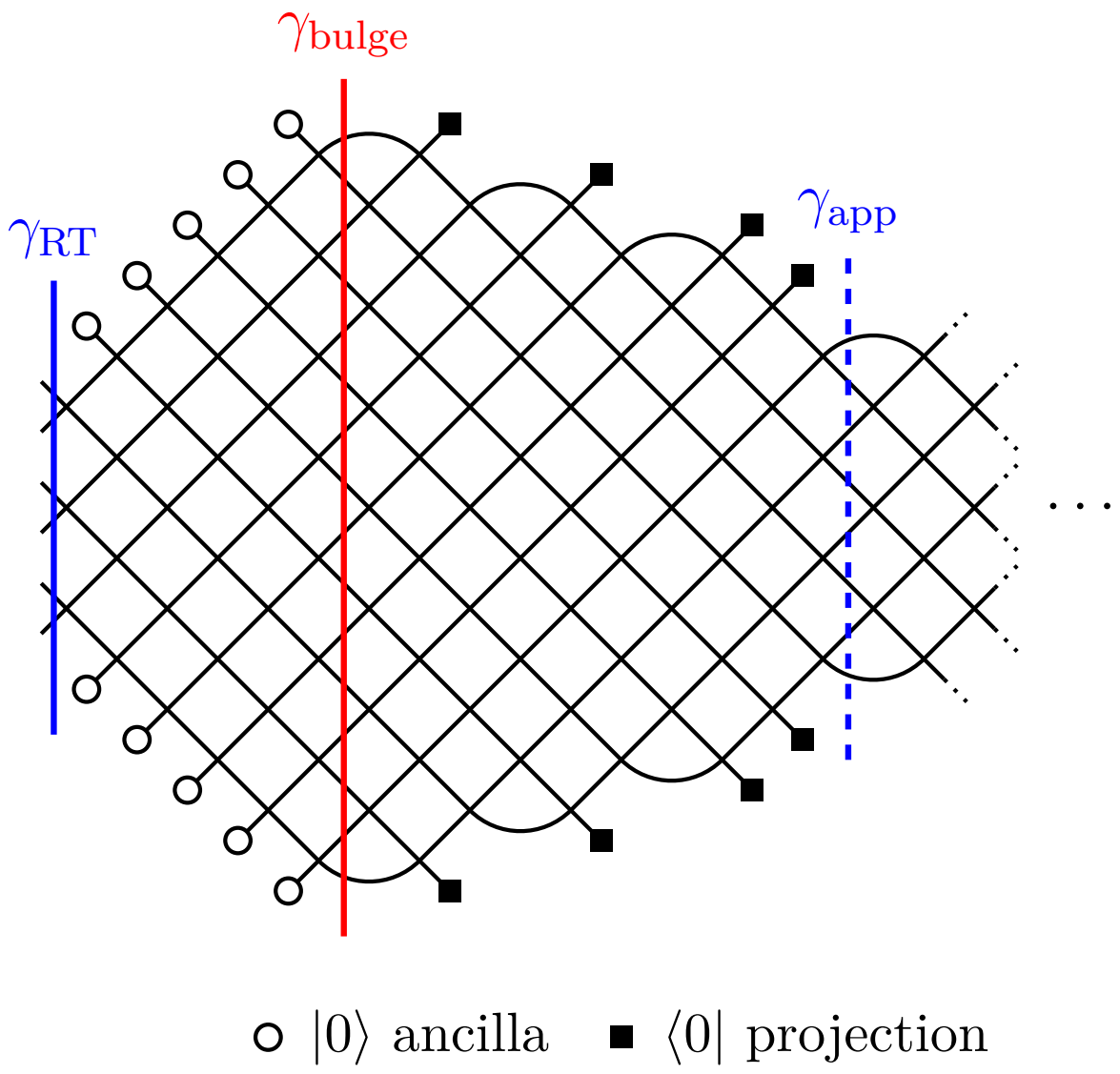
\begin{figure}[h!]
    \centering
\begin{tikzpicture}[scale=0.35,
  anc/.style={circle, draw=black, fill=white, thick, inner sep=0pt, minimum size=5pt},
  proj/.style={rectangle, fill=black, inner sep=0pt, minimum size=4.5pt}]
\draw[thick] (1,2) -- (6,7);  \draw[thick] (8,7) -- (9,6);
\draw[thick] (11,6) -- (12,5); \draw[thick] (14,5) -- (16,3);
\draw[thick] (1,-2) -- (6,-7); \draw[thick] (8,-7) -- (9,-6);
\draw[thick] (11,-6) -- (12,-5); \draw[thick] (14,-5) -- (16,-3);
\foreach \y in {2,0,-2} {
  \draw[thick] (0.5,\y+0.5) -- (1,\y) -- (0.5,\y-0.5);
}
\draw[thick] (1,2) -- (9,-6);   \draw[thick] (1,-2) -- (9,6);
\draw[thick] (1,0) -- (8,7);    \draw[thick] (1,0) -- (8,-7);
\draw[thick] (2,3) -- (11,-6);  \draw[thick] (2,-3) -- (11,6);
\draw[thick] (3,4) -- (12,-5);  \draw[thick] (3,-4) -- (12,5);
\draw[thick] (4,5) -- (14,-5);  \draw[thick] (4,-5) -- (14,5);
\draw[thick] (5,6) -- (15,-4);  \draw[thick] (5,-6) -- (15,4);
\draw[thick] (6,7) -- (16,-3);  \draw[thick] (6,-7) -- (16,3);
\draw[thick] (9,6) -- (18,-3);  \draw[thick] (9,-6) -- (18,3);
\draw[thick] (12,5) -- (19,-2); \draw[thick] (12,-5) -- (19,2);
\draw[thick] (16,3) -- (19,0);  \draw[thick] (16,-3) -- (19,0);
\draw[thick] (18,3) -- (19,2);  \draw[thick] (18,-3) -- (19,-2);

\foreach \y in {2,0,-2} {
  \draw[thick] (19,\y) -- ++(0.4,0.4);  \draw[thick] (19,\y) -- ++(0.4,-0.4);
  \draw[thick, dotted] (19.4,\y+0.4) -- ++(0.45,0.45);
  \draw[thick, dotted] (19.4,\y-0.4) -- ++(0.45,-0.45);
}
\draw[thick] (18,3) -- ++(0.4,0.4);   \draw[thick, dotted] (18.4,3.4) -- ++(0.45,0.45);
\draw[thick] (18,-3) -- ++(0.4,-0.4); \draw[thick, dotted] (18.4,-3.4) -- ++(0.45,-0.45);
\node at (21.2,0) {$\cdots$};

\foreach \x/\y in {2/3,3/4,4/5,5/6,6/7} {
  \draw[thick] (\x,\y) -- ++(-0.6,0.6) node[anc] {};
  \draw[thick] (\x,-\y) -- ++(-0.6,-0.6) node[anc] {};
}
\foreach \x/\y in {8/7,11/6,14/5,15/4} {
  \draw[thick] (\x,\y) -- ++(0.6,0.6) node[proj] {};
  \draw[thick] (\x,-\y) -- ++(0.6,-0.6) node[proj] {};
}
\foreach \x/\y in {6/7,9/6,12/5,16/3} {
  \draw[thick] (\x,\y) to[out=45,in=135] (\x+2,\y);
  \draw[thick] (\x,-\y) to[out=-45,in=-135] (\x+2,-\y);
}

\draw[blue, very thick] (0.75,-4.5) -- (0.75,4.5)
   node[above] {$\gamma_{\text{RT}}$};
\draw[red, very thick] (6.5,-8.5) -- (6.5,8.5)
   node[above] {$\gamma_{\text{bulge}}$};
\draw[blue, very thick, dashed] (16.5,-5) -- (16.5,5)
   node[above] {$\gamma_{\text{app}}$};

\node[anc] at (5,-10.5) {};
\node[right, font=\small] at (5.4,-10.5) {$\ket{0}$ ancilla};
\node[proj] at (12,-10.5) {};
\node[right, font=\small] at (12.4,-10.5) {$\bra{0}$ projection};
\end{tikzpicture}
\caption{Tensor network representing an entanglement wedge. Ancillas prepared in $\ket{0}$ are inserted on the left and legs are projected onto $\bra{0}$ on the right, so that every vertex can be interpreted as a unitary. Where a projection would be followed by a fresh ancilla, the leg is instead fed directly into the neighbouring vertex. The Ryu--Takayanagi surface $\gamma_{\text{RT}}$, the bulge $\gamma_{\text{bulge}}$ and the appetizer $\gamma_{\text{app}}$ are shown as vertical cuts through the network.}
\label{fig:TNlunch}
\end{figure}

The claim of equation \ref{eq:gravityPL} is motivated by a tensor network model of the spatial geometry of the entanglement wedge. 
We illustrate this in \cref{fig:TNlunch}.
The tensor network prepares the state on the boundary by a series of contractions. 
In this model, most of the tensors can be viewed as unitary gates, but tensors in the regions where the network is becoming thinner need to be viewed as unitaries with an additional projection on some of the legs. 
For a network composed of Haar random tensors, operators supported in the full entanglement wedge can be represented on the boundary legs. 
However, past the appetizer surface, where projections appear, these operators may be represented only by high complexity operators in $A$. 

In more detail, consider the problem of mapping from the boundary Hilbert space to the bulk Hilbert space describing the interior of the lunch. 
Let $\ket{\alpha}$ be the state on the bulk legs of the tensor network, along with the legs through the cut $\gamma_{\text{RT}}$. 
Then the network prepares a boundary state according to 
\begin{align}
    \ket{s} \propto \bra{0}^{\otimes m_R}\mathbf{U}_{TN} \ket{\alpha}\ket{0}^{\otimes m_L} \equiv \mathbf{K}_{TN} | \alpha \rangle \: .
\end{align}
Here, $\mathbf{U}_{TN}$ is the action of the tensor network where we view each tensor as a unitary, $\ket{0}^{\otimes m_L}$ are the ancilla qubits inserted on the left side of the network as it widens, and $\bra{0}^{\otimes m_R}$ are the ancilla qubits projected onto on the right side of the network as it thins again. 
To invert this and recover $\ket{\alpha}$ from $\ket{s}$ is non-trivial because of the projections.
The work \cite{brown2020python} gives an algorithm, similar to Grover's search algorithm, to do this inversion. 
The algorithm works well provided the full tensor network map $\mathbf{K}_{TN}$ is approximately isometric \cite{brown2020python, Waddell:2026yhd}; concretely, if
\begin{equation}
    \| 2^{m_{R}} \mathbf{K}_{TN}^{\dagger} \mathbf{K}_{TN} - \mathcal{I} \| \leq \eta \: ,
\end{equation}
then the worst case error of the decoder $\mathcal{D}$ is
\begin{equation}
    \text{err}(\mathbf{U}_{TN}, \mathcal{D}) \leq \frac{\pi}{2} \left( 2^{-m_{R}/2} + c \eta \right)
\end{equation}
for some constant universal $c > 0$. 
The algorithm has a complexity of
\begin{align}
    \mathcal{C} = \mathcal{C}_0 2^{m_R / 2} \: ,
\end{align}
with $\mathcal{C}_0$ polynomial in $m_R$ and in the number of qubits describing the bulk. 
To relate this to the geometry of the lunch, rather than to the geometry of a tensor network, they argue that $m_R$ should be associated with the area difference between the bulge and the appetizer, up to certain constant factors, which matches this complexity with that in equation \eqref{eq:gravityPL}.  

Some consistency checks on the python's lunch proposal are given in \cite{may2024cryptographic, engelhardt2021world}.
As well, optimality of the Grover search algorithm in a random oracle model is proven in \cite{Waddell:2026yhd}.

We can understand the python's lunch problem in the language of the Choi problem. 
The tensor network of figure \ref{fig:TNlunch} prepare a maximally entangled state between the open legs on the left and open legs on the right whenever $\mathbf{K}_{TN}$ is isometric. 
We can also view the tensor network as acting on one end of the maximally entangled state to prepare $\ket{\psi}_{LR}=\mathcal{I}_L\otimes (\mathbf{K}_{TN})_{R'\rightarrow R}\ket{\Psi^+}_{LR'}$.
The goal in the python's lunch problem is to invert the map $\mathbf{K}_{TN}$ and hence return this to the Bell state $\ket{\Psi^+}_{LR'}$, which is just the Choi problem. 
In this presentation though the unrestricted complexity of the Choi state is not apparent, since the only state preparation procedure being considered is the projective tensor network (whereas the unrestricted complexity considers a unitary circuit state preparation circuit). 
We discuss the connection between state preparation procedures and projective tensor networks in the next section. 

\subsection{From state preparation to a python's lunch} \label{sec:pl_refol}

In the Choi setting, we begin with a two-sided unitary circuit $U_{LR}$ preparing $| \Psi^V \rangle_{LR}$, and want to understand the complexity of the corresponding Choi isometry $V_{R'\rightarrow R}$.
In this section we discuss manipulations that relate the circuit $U$ to the projective tensor network picture of the last section. 
These manipulations apply to any bipartite states produced by unitary circuits, regardless of whether or not they are maximally entangled and therefore the Choi state of some isometry.\footnote{They may therefore be of more general interest beyond the setting of the Choi problem, as a means of extracting a ``geometric'' tensor network description from a unitary state preparation.} 
But when applied to a Choi state, once we obtain a projective tensor network, the Grover search algorithm described in the last subsection then gives a method of applying the Choi unitary $V$, and allows us to upper bound the complexity of the Choi unitary in terms of the number of projections which appear. 
This constitutes another upper bound strategy for the Choi problem, complementary to the magic based upper bound presented earlier. 

In the gravity context the state $|\Psi^V \rangle_{LR}$ is a boundary state, and the circuit $U_{LR}$ that prepares $| \Psi^V \rangle$ gives insight into this boundary state.
Meanwhile, the projective tensor network picture is meant to capture aspects of the bulk geometry. 
Procedures for moving from boundary circuit to bulk tensor network are then extracting aspects of boundary data to determine the bulk geometry. 
Because the starting point is the boundary circuit, such a procedure is relating bulk geometry to aspects of the boundary state that go beyond entanglement properties, the usual boundary data related to bulk geometry.  

Let us now define the setting more carefully. 
Consider a bipartite state $| \Psi^V \rangle_{LR}$, which we assume is maximally entangled across $L:R$ and hence is the Choi state for some isometry $V_{R'\rightarrow R}$.  
We assume $d_L\leq d_R$ without loss of generality. 
This state is prepared by a unitary circuit $U_{LR}$ from the maximally entangled state on $LR'$ along with some possible ancilla on $A$, where $AR'$ makes up system $R$,\footnote{Note that unlike in earlier sections, we take the state preparation circuit to start with the maximally entangled state. This has nearly the same complexity as the all zero state, so this doesn't affect the definition of the Choi problem. This choice will be convenient later due to the fact that it means the trivial state preparation unitary $\mathcal{I}_{LR}$ coincides with the trivial Choi unitary $\mathcal{I}_R$.}
\begin{equation}
    \ket{\Psi^V}_{LR} = U_{LR} \ket{\Psi^+}_{LR'}\ket{0}_A \: .
\end{equation}
We then wish to construct $V_{R'\rightarrow R}$ such that $| \Psi^V \rangle_{LR} = V_{R'\rightarrow R} | \Psi^+ \rangle_{LR'}$.
Applying $V_{R'\rightarrow R}^\dagger$ amounts to decoding the python's lunch. 
Thus the magic-based upper bound on the Choi problem also applies to the python's lunch problem: low-magic states cannot contain a lunch.

Of course our magic-based upper bound is not the only strategy for the Choi problem. 
Other strategies lead to a geometric picture based on projective tensor networks, as in the formulation of the python's lunch setting given in the last section. 
One naive way to construct $V_{R'\to R}$ from $| \Psi^V \rangle_{LR}$ would be to post-select on $L$ with the maximally entangled state:\footnote{Generically, a state will need to be renormalized after post-selection. Normalization will not be important here, so we neglect these numerical factors.}
\begin{equation} \label{eq:naive}
    V_{L\to R} = \left( \bra{\Psi^+}_{LR'} \otimes \mathbb{I}_{R} \right) U_{R'R} \ket{\Psi^+}_{R'R'}\ket{0}_A \: .
\end{equation}
This uses $2n_L$ qubits of post-selection, which we define as the \textit{projective cost} of $U_{LR}$ in this construction.  

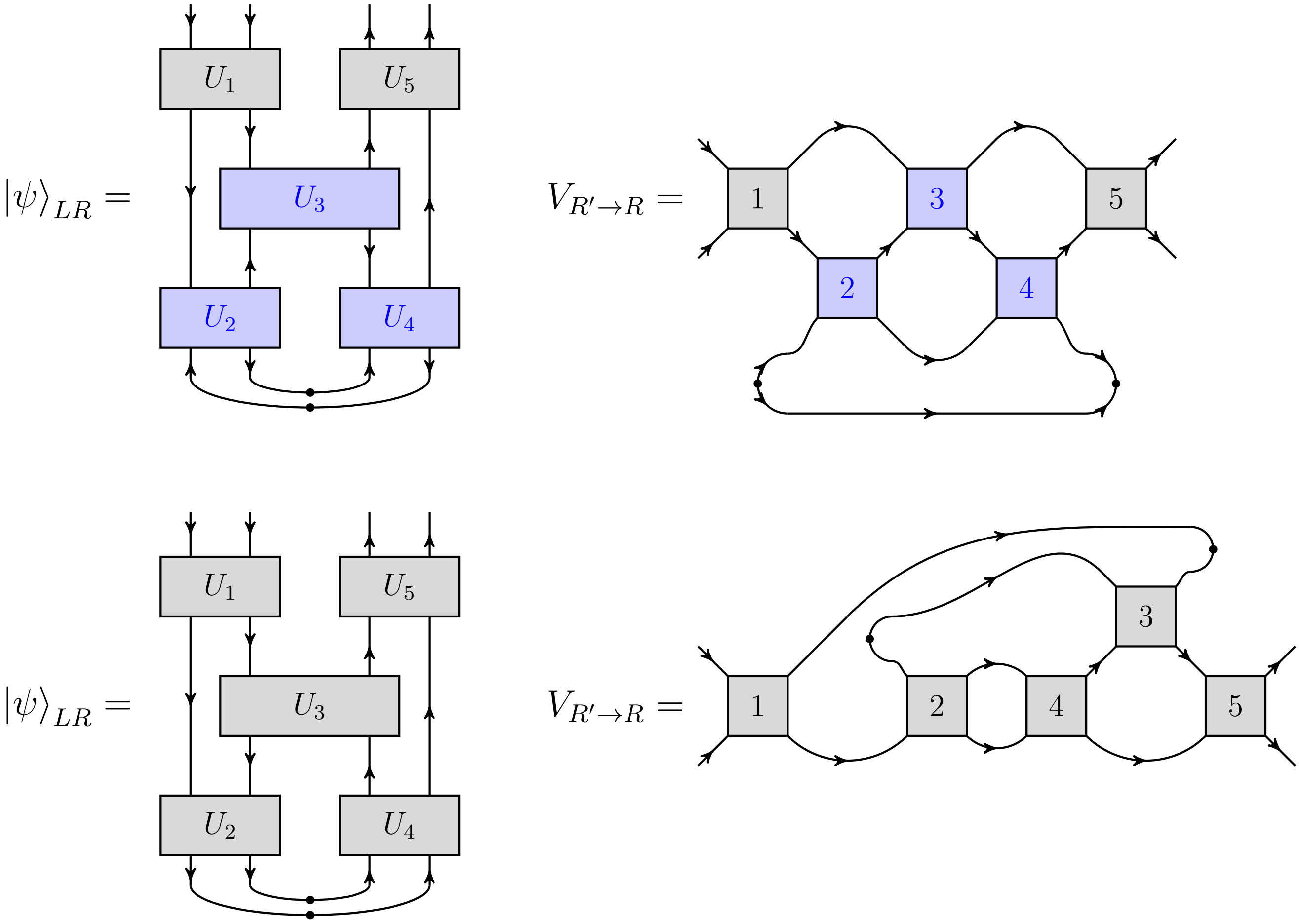
\begin{figure}
    \centering
    \tikzset{
      gate/.style={draw, thick, fill=white, minimum width=1.6cm, minimum height=1cm},
      flow/.style={thick, decoration={markings, mark=at position #1 with {\arrow{>}}},
                   postaction={decorate}},
      flow/.default=0.5,
      bendpt/.style={circle, fill=black, inner sep=0pt, minimum size=3.5pt}
    }
    \begin{tikzpicture}[scale=0.8,thick]
        \node[scale=1.2,anchor=east] at (-0.25,2.5) {$\ket{\psi}_{LR}=$};
        \draw[fill=blue!20] 
            (0,0) rectangle (2,1)
            (1,2) rectangle (4,3)
            (3,0) rectangle (5,1);
        \node[blue] at (1,0.5) {$U_2$};
        \node[blue] at (2.5,2.5) {$U_3$};
        \node[blue] at (4,0.5) {$U_4$};
        \draw[fill=gray!30]
            (0,4) rectangle (2,5)
            (3,4) rectangle (5,5);
        \node at (1,4.5) {$U_1$};
        \node at (4,4.5) {$U_5$};
        \draw[flow] (0.5,5.75) -- (0.5,5);
        \draw[flow] (1.5,5.75) -- (1.5,5);
        \draw[flow] (3.5,5) -- (3.5,5.75);
        \draw[flow] (4.5,5) -- (4.5,5.75);
        \draw[flow] (0.5,-0.5) -- (0.5,0);
        \draw[flow=0.85] (1.5,0) -- (1.5,-0.5);
        \draw[flow] (3.5,-0.5) -- (3.5,0);
        \draw[flow=0.85] (4.5,0) -- (4.5,-0.5);
        \draw (0.5,-0.5) arc (-180:0:2 and 0.5);
        \draw (1.5,-0.5) arc (-180:0:1 and 0.25);
        \fill (2.5,-0.75) circle (2pt);
        \fill (2.5,-1) circle (2pt);
        \draw[flow] (0.5,4) -- (0.5,1);
        \draw[flow] (1.5,1) -- (1.5,2);
        \draw[flow] (1.5,4) -- (1.5,3);
        \draw[flow] (3.5,2) -- (3.5,1);
        \draw[flow] (3.5,3) -- (3.5,4);
        \draw[flow] (4.5,1) -- (4.5,4);
        \begin{scope}[shift={(9.5,2)}]
            \node[scale=1.2,anchor=east] at (-0.5,0.5) {$V_{R'\to R}=$}; 
            \draw[fill=gray!30] (0,0) rectangle (1,1);
            \node at (0.5,0.5) {1};
            \draw[fill=blue!20] 
                (1.5,-0.5) rectangle (2.5,-1.5)
                (3,0) rectangle (4,1)
                (4.5,-0.5) rectangle (5.5,-1.5);
            \node[blue] at (2,-1) {2};
            \node[blue] at (3.5,0.5) {3};
            \node[blue] at (5,-1) {4};
            \draw[fill=gray!30] (6,0) rectangle (7,1);
            \node at (6.5,0.5) {5};
            \draw[flow] (-0.5,-0.5) -- (0,0);
            \draw[flow] (-0.5,1.5) -- (0,1);
            \draw
                (1,1) -- (1.5,1.5)
                (2.5,1.5) -- (3,1);
            \draw[flow] (1.5,1.5) arc (135:45:0.707107);
            \draw
                (4,1) -- (4.5,1.5)
                (5.5,1.5) -- (6,1);
            \draw[flow] (4.5,1.5) arc (135:45:0.707107);
            \draw[flow] (1,0) -- (1.5,-0.5);
            \draw[flow] (2.5,-0.5) -- (3,0);
            \draw[flow] (4,0) -- (4.5,-0.5);
            \draw[flow] (5.5,-0.5) -- (6,0);
            \draw[flow] (7,0) -- (7.5,-0.5);
            \draw[flow] (7,1) -- (7.5,1.5);
            \draw 
                (2.5,-1.5) -- (3,-2)
                (4.5,-1.5) -- (4,-2);
            \draw[flow] (3,-2) arc (-135:-45:0.707107);
            \draw (1,-2.1) to[out=0,in=225] (1.5,-1.5);
            \draw (5.5,-1.5) to[out=-45,in=180] (6,-2.1);
            \draw[flow] (0.5,-2.6) arc (180:90:0.5);
            \draw[flow] (0.5,-2.6) arc (180:270:0.5);
            \fill (0.5,-2.6) circle (2pt);
            \draw[flow] (6,-2.1) arc (90:0:0.5);
            \draw[flow] (6,-3.1) arc (-90:0:0.5);
            \fill (6.5,-2.6) circle (2pt);
            \draw[flow] (1,-3.1) -- (6,-3.1);
        \end{scope}
        \begin{scope}[shift={(0,-8.5)}]
            \node[scale=1.2,anchor=east] at (-0.25,2.5) {$\ket{\psi}_{LR}=$};
            \draw[fill=gray!30]
                (0,0) rectangle (2,1)
                (1,2) rectangle (4,3)
                (3,0) rectangle (5,1)
                (0,4) rectangle (2,5)
                (3,4) rectangle (5,5);
            \node at (1,0.5) {$U_2$};
            \node at (2.5,2.5) {$U_3$};
            \node at (4,0.5) {$U_4$};
            \node at (1,4.5) {$U_1$};
            \node at (4,4.5) {$U_5$};
            \draw[flow] (0.5,5.75) -- (0.5,5);
            \draw[flow] (1.5,5.75) -- (1.5,5);
            \draw[flow] (3.5,5) -- (3.5,5.75);
            \draw[flow] (4.5,5) -- (4.5,5.75);
            \draw[flow=0.85] (0.5,0) -- (0.5,-0.5);
            \draw[flow=0.85] (1.5,0) -- (1.5,-0.5);
            \draw[flow] (3.5,-0.5) -- (3.5,0);
            \draw[flow] (4.5,-0.5) -- (4.5,0);
            \draw (0.5,-0.5) arc (-180:0:2 and 0.5);
            \draw (1.5,-0.5) arc (-180:0:1 and 0.25);
            \fill (2.5,-0.75) circle (2pt);
            \fill (2.5,-1) circle (2pt);
            \draw[flow] (0.5,4) -- (0.5,1);
            \draw[flow] (1.5,2) -- (1.5,1);
            \draw[flow] (1.5,4) -- (1.5,3);
            \draw[flow] (3.5,1) -- (3.5,2);
            \draw[flow] (3.5,3) -- (3.5,4);
            \draw[flow] (4.5,1) -- (4.5,4);
        \end{scope}
        \begin{scope}[shift={(9.5,-6.5)}]
            \node[scale=1.2,anchor=east] at (-0.5,0.5) {$V_{R'\to R}=$}; 
            \draw[fill=gray!30]
                (0,0) rectangle (1,1) 
                (3,0) rectangle (4,1) 
                (5,0) rectangle (6,1) 
                (6.5,1.5) rectangle (7.5,2.5) 
                (8,0) rectangle (9,1); 
            \node at (0.5,0.5) {1};
            \node at (3.5,0.5) {2};
            \node at (5.5,0.5) {4};
            \node at (7,2) {3};
            \node at (8.5,0.5) {5};
            \draw[flow] (-0.5,-0.5) -- (0,0);
            \draw[flow] (-0.5,1.5) -- (0,1);
            \draw (1,1) -- (2,2);
            \draw (7.5,2.5) to[out=45,in=180] (7.75,2.75);
            \draw (7.75,2.75) arc (-90:90:0.375);
            \draw[flow] (2,2) to[out=45,in=180] (7.75,3.5);
            \fill (8.125,3.125) circle (2pt);
            \draw[flow] (1,0) arc (-135:-45:1.414214);
            \draw (3,1) to[out=135,in=0] (2.75,1.25);
            \draw (2.75,1.25) arc (-90:-270:0.375);
            \draw[flow] (2.75,2) to[out=0,in=135] (6.25,2.75);
            \draw (6.25,2.75) -- (6.5,2.5);
            \fill (2.375,1.625) circle (2pt);
            \draw[flow] (4,1) arc (135:45:0.707107);
            \draw[flow] (4,0) arc (-135:-45:0.707107);
            \draw[flow] (6,0) arc (-135:-45:1.414214);
            \draw[flow] (7.5,1.5) -- (8,1);
            \draw[flow] (6,1) -- (6.5,1.5);
            \draw[flow] (9,1) -- (9.5,1.5);
            \draw[flow] (9,0) -- (9.5,-0.5);
        \end{scope}
    \end{tikzpicture}
    \caption{Two refoliations of the same example circuit preparing $|\psi\rangle_{LR}$ with $n_L = n_R = 2$ from a maximally entangled state (left). The circuit would initially be read from bottom to top; arrows indicate the refoliation of the circuit to obtain $V_{R'\to R}$ (right). In the upper refoliation, unitaries $U_2$, $U_3$, and $U_4$ (coloured \textcolor{blue}{blue}) are transformed as shown in figure \ref{fig:transform}. Note that in both refoliations, an additional projection onto one EPR pair is required to obtain a valid circuit.}
    \label{fig:refoliation}
\end{figure}

The naive construction of equation \eqref{eq:naive} does not take advantage of any properties of $U_{LR}$, and we might hope to find a more efficient construction for appropriately structured unitaries $U_{LR}$. 
For example, we can consider a circuit implementation of $U_{LR}$, as in the left of figure \ref{fig:refoliation}. 
One method for going from a state preparation circuit to a projective tensor network is given in \cite{brown2020python} (see figure 10 there).
This procedure involves ``refoliating'' the circuit to interpret it as a map from $L$ to $R$.
Rather than running the circuit vertically, we begin with the $L$ output and sweep back through the circuit towards the $R$ output. 
The choice of refoliation is not unique; two possible choices are indicated by arrows in figure \ref{fig:refoliation}, leading to two different constructions of $V_{R'\to R}$.\footnote{These different choices of refoliation are similar to Brown et al.'s different choices of ``sweeping out'' a given spatial slice of an evaporating black hole geometry. See for example figures 14 and 16 in \cite{brown2020python}.}

\begin{figure}
    \centering
    \tikzset{
      gate/.style={draw, thick, fill=white, minimum width=1.6cm, minimum height=1cm},
      flow/.style={thick, decoration={markings, mark=at position #1 with {\arrow{>}}},
                   postaction={decorate}},
      flow/.default=0.5,
      bendpt/.style={circle, fill=black, inner sep=0pt, minimum size=3.5pt}
    }
    \begin{tikzpicture}[scale=0.8,thick]
        \draw[fill=blue!20] (0,0) rectangle (2,1);
        \node[blue] at (1,0.5) {$U$};
        \draw[flow] (0.5,-0.75) -- (0.5,0);
        \draw[flow] (0.5,1.75) -- (0.5,1);
        \draw[flow] (1.5,0) -- (1.5,-0.75);
        \draw[flow] (1.5,1) -- (1.5,1.75);
        \draw[->, thick] (2.5,0.5) -- (3.5,0.5);
        \draw[fill=blue!20] (4.5,0) rectangle (6.5,1);
        \node[blue] at (5.5,0.5) {$U$};
        \draw[flow] (5,-0.75) -- (5,0);
        \draw (5,1.5) -- (5,1);
        \draw (5,1.5) arc (0:180:0.5 and 0.5);
        \fill (4.5,2) circle (2pt);
        \draw[flow=0.18] (4,-0.75) -- (4,1.5);
        \draw (6,0) -- (6,-0.5);
        \draw (6,-0.5) arc (180:360:0.5 and 0.5);
        \fill (6.5,-1) circle (2pt);
        \draw[flow=0.82] (7,-0.5) -- (7,1.75);
        \draw[flow] (6,1) -- (6,1.75);
    \end{tikzpicture}
    \caption{The gate transformation required in the horizontal refoliation in the top line of figure \ref{fig:refoliation}. Such transformations have appeared previously in \cite{bertini_exact_2019}. For gates described by a generic unitary, this requires post-selection into a single EPR pair. Each gate transformed in this way increases the projective cost of $V_{R'\to R}$ in figure \ref{fig:refoliation} by 2.}
    \label{fig:transform}
\end{figure}
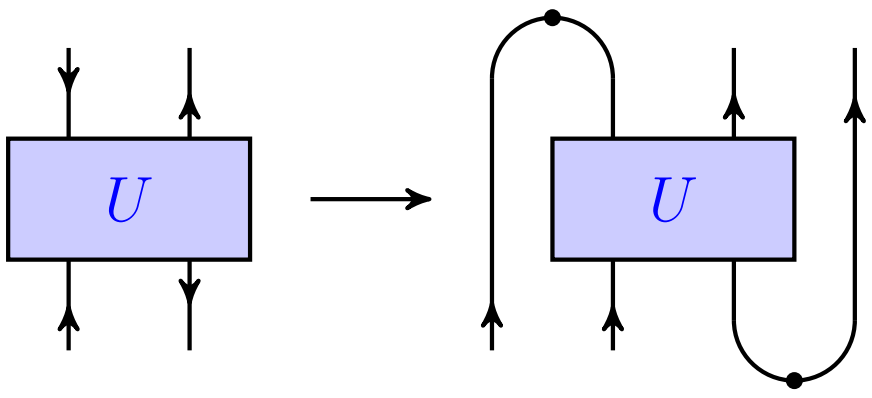

In finding such a refoliation, we are forced to reinterpret the directionality of the map defined by the gates in the brickwork circuit. For generic gates, writing the resulting map in terms of unitaries requires the use of post-selection. 
In the upper refoliation of figure \ref{fig:refoliation} -- which we refer to as the ``horizontal refoliation'' -- an extensive number of gates must be transformed as in figure \ref{fig:transform}. This leads to a projective cost scaling with the number of gates in the circuit. Additional post-selection is required from reinterpreting one EPR pair connecting gates $U_2$ and $U_4$; generically, this increase in the projective cost will scale with (half) the width of the circuit.

Alternatively, post-selection in the lower refoliation is sourced by gates spanning the $L:R$ partition; we will refer to this as the ``spanning gate refoliation.'' In the example of figure \ref{fig:refoliation}, a single EPR pair projection is required from the connection between gates $U_1$ and $U_3$. These spanning gates are the only source of post-selection in this refoliation; consider a tensor product unitary $U_{LR}=U_L\otimes U_R$, whose refoliation only requires reversing the direction of unitary maps:
\begin{equation}
    \ket{\Psi^V}_{LR}= U_{L}\otimes U_{R'A}\ket{\Psi^+}_{LR'}\ket{0}_A = \mathcal{I}_L\otimes U_{R'A}U_L^T\ket{\Psi^+}_{LR'}\ket{0}_A
\end{equation}
Such a refoliation involves no post-selection.\footnote{The tensor network associated with a boundary state prepared by a factorizing unitary acting on an entangled state was also considered by \cite{zhao_quantum_2020}, where the volume of the interior was related to the ``uncomplexity'' of the state and its subsystems \cite{brown_second_2018}.} In a generic brickwork model, the resulting projective cost scales with (half) the height of the circuit.

In fact, there is an alternative way to understand projective cost in the spanning gate refoliation.
Assume that $| \Psi^V \rangle_{LR}$ is prepared by a unitary $U$ which involves $s$ 2-qubit gates spanning the $L:R$ bipartition, along with an arbitrary number of gates acting on $L$ and $R$ separately.
For each such spanning gate $S$, we can transform it into a tensor product unitary along with the use of 4 qubits of projection,
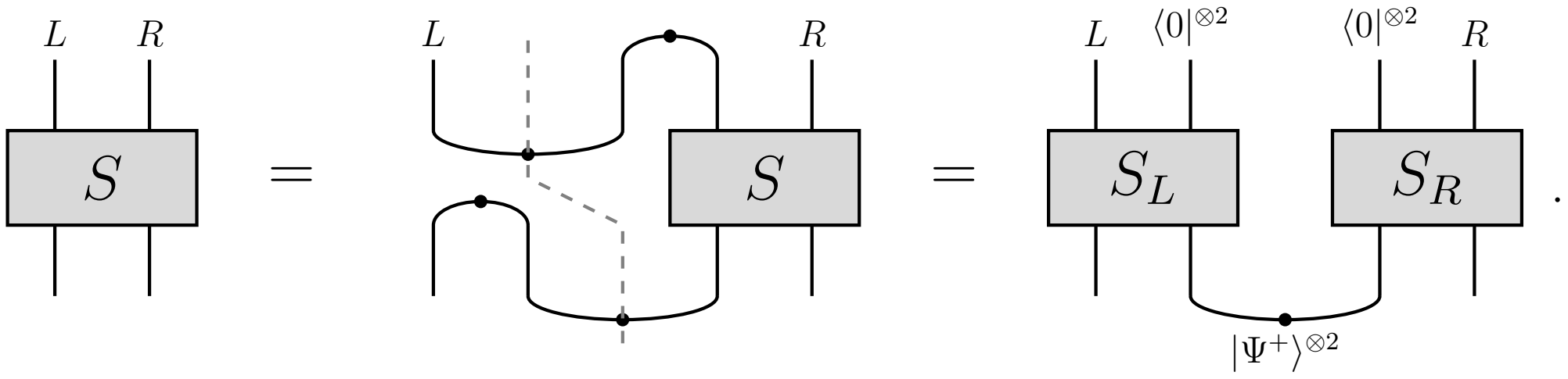
\begin{equation}
    \vcenter{\hbox{
    \begin{tikzpicture}[thick,scale=0.8]
        \draw[fill=gray!30] (0,0) rectangle (2,1);
        \draw
            (0.5,-0.75) -- (0.5,0)
            (1.5,-0.75) -- (1.5,0)
            (0.5,1) -- (0.5,1.75)
            (1.5,1) -- (1.5,1.75);
        \node[scale=1.25] at (1,0.5) {$S$};
        \node[scale=0.75,anchor=south] at (0.5,1.75) {$L$};
        \node[scale=0.75,anchor=south] at (1.5,1.75) {$R$};
        \node[scale=1.25] at (3,0.5) {$=$};
        \begin{scope}[shift={(4,0)}]
            \draw
                (0.5,-0.75) -- (0.5,0)
                arc (0.5,0) (180:0:0.5 and 0.25)
                (1.5,0) -- (1.5,-0.75)
                (1.5,-0.75) arc (-180:0:1 and 0.25)
                (3.5,-0.75) -- (3.5,0)
                (4.5,-0.75) -- (4.5,0)
                (4.5,1) -- (4.5,1.75)
                (3.5,1) -- (3.5,1.75)
                (3.5,1.75) arc (0:180:0.5 and 0.25)
                (2.5,1.75) -- (2.5,1)
                (2.5,1) arc (0:-180:1 and 0.25)
                (0.5,1) -- (0.5,1.75);
            \fill (2.5,-1) circle (2pt);
            \fill (1.5,0.75) circle (2pt);
            \fill (1,0.25) circle (2pt);
            \fill (3,2) circle (2pt);
            \draw[fill=gray!30] (3,0) rectangle (5,1);
            \node[scale=1.25] at (4,0.5) {$S$};
            \node[scale=0.75,anchor=south] at (0.5,1.75) {$L$};
            \node[scale=0.75,anchor=south] at (4.5,1.75) {$R$};
            \node[scale=1.25] at (6,0.5) {$=$};
            \draw[dashed,gray] (2.5,-1.25) -- (2.5,0) -- (1.5,0.5) -- (1.5,2);
        \end{scope}
        \begin{scope}[shift={(11,0)}]
            \draw[fill=gray!30] (0,0) rectangle (2,1);
            \node[scale=1.25] at (1,0.5) {$S_L$};\draw[fill=gray!30] (3,0) rectangle (5,1);
            \node[scale=1.25] at (4,0.5) {$S_R$};
            \draw
                (0.5,-0.75) -- (0.5,0)
                (1.5,0) -- (1.5,-0.75)
                (1.5,-0.75) arc (-180:0:1 and 0.25)
                (3.5,-0.75) -- (3.5,0)
                (4.5,-0.75) -- (4.5,0)
                (0.5,1) -- (0.5,1.75)
                (1.5,1) -- (1.5,1.75)
                (3.5,1) -- (3.5,1.75)
                (4.5,1) -- (4.5,1.75);
            \fill (2.5,-1) circle (2pt);
            \node[scale=0.75,anchor=north] at (2.5,-1) {$|\Psi^+\rangle^{\otimes2}$};
            \node[scale=0.75,anchor=south] at (0.5,1.75) {$L$};
            \node[scale=0.75,anchor=south] at (4.5,1.75) {$R$};
            \node[scale=0.75,anchor=south] at (1.5,1.75) {$\langle0|^{\otimes2}$};
            \node[scale=0.75,anchor=south] at (3.5,1.75) {$\langle0|^{\otimes2}$};
        \end{scope}
    \end{tikzpicture} 
    }} \: .
\end{equation}
In the final equality, we have defined $S_L$ to incorporate all unitaries on the left of the dashed line (in particular the changes of basis needed to rewrite post-selection in the computational basis) and $S_R$ to incorporate those on the right of the dashed line (including $S$).
The procedure effectively teleports $L$ to the right, implements $S$, then teleports $L$ back to the left. 

Using this teleportation trick, we can rewrite $U$ as an isometry followed by 4 qubits of post-selection per spanning gate,
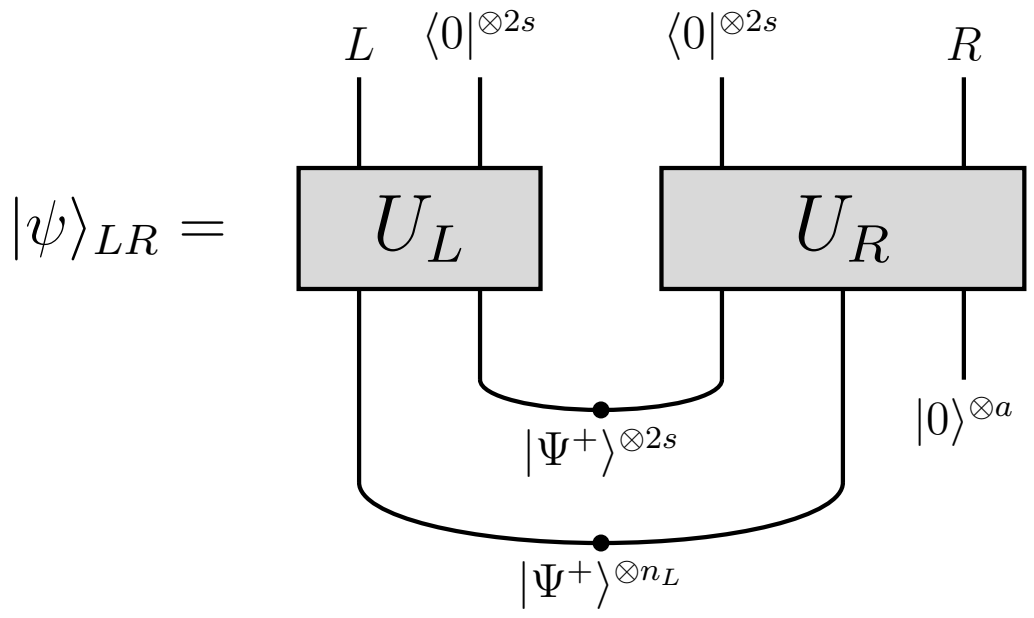
\begin{equation}
    \vcenter{\hbox{
\begin{tikzpicture}[thick,scale=0.8]
        \node[scale=1] at (-1.5,0.5) {$|\psi\rangle_{LR} = $};
        \draw[fill=gray!30] (0,0) rectangle (2,1);
        \node[scale=1.25] at (1,0.5) {$U_L$};
        \draw[fill=gray!30] (3,0) rectangle (6,1);
        \node[scale=1.25] at (4.5,0.5) {$U_R$};
        \draw
            (0.5,0) -- (0.5,-1.6)
            (0.5,-1.6) arc (-180:0:2 and 0.5)
            (4.5,-1.6) -- (4.5,0)
            (1.5,0) -- (1.5,-0.75)
            (1.5,-0.75) arc (-180:0:1 and 0.25)
            (3.5,-0.75) -- (3.5,0)
            (5.5,-0.75) -- (5.5,0)
            (0.5,1) -- (0.5,1.75)
            (1.5,1) -- (1.5,1.75)
            (3.5,1) -- (3.5,1.75)
            (5.5,1) -- (5.5,1.75);
        \fill (2.5,-2.1) circle (2pt);
        \fill (2.5,-1) circle (2pt);
        \node[scale=0.75,anchor=north] at (2.5,-1) {$|\Psi^+\rangle^{\otimes 2s}$};
        \node[scale=0.75,anchor=north] at (2.5,-2.1) {$|\Psi^+\rangle^{\otimes n_L}$};
        \node[scale=0.75,anchor=north] at (5.5,-0.75) {$|0\rangle^{\otimes a}$};
        \node[scale=0.75,anchor=south] at (0.5,1.75) {$L$};
        \node[scale=0.75,anchor=south] at (5.5,1.75) {$R$};
        \node[scale=0.75,anchor=south] at (1.5,1.75) {$\langle0|^{\otimes 2s}$};
        \node[scale=0.75,anchor=south] at (3.5,1.75) {$\langle0|^{\otimes 2s}$};
    \end{tikzpicture}
    }}
\end{equation}
where now $U_{L}\otimes U_R$ incorporates all $s$ spanning gates and required basis changes. 
Once $U$ is in this form, we can move $U_L$ to the right via the transpose trick, and then use the post-selection on the left and the equation $\braket{0}{\Psi^+}\propto \ket{0}$ to obtain
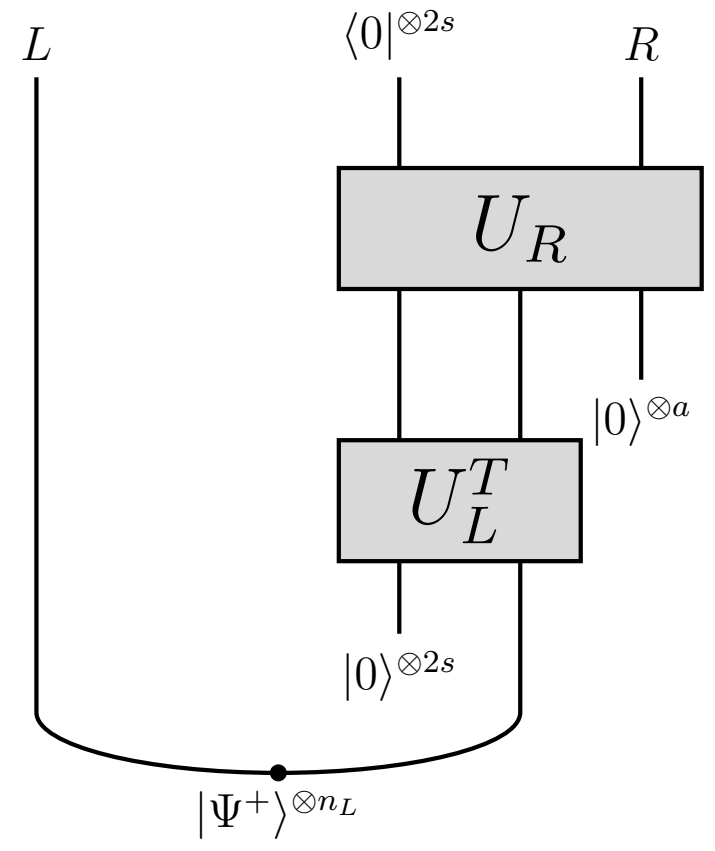
\begin{equation} \label{eq:VLR_dyn1}
    \vcenter{\hbox{
\begin{tikzpicture}[thick,scale=0.8]
        \node[scale=1] at (-1.7,-0.6) {$|\psi\rangle_{LR} =$};
        \draw[fill=gray!30] (3,0) rectangle (6,1);
        \node[scale=1.25] at (4.5,0.5) {$U_R$};
        \draw[fill=gray!30] (3,-2.25) rectangle (5,-1.25);
        \node[scale=1.25] at (4,-1.75) {$U_L^T$};
        \draw
            (3.5,-1.25) -- (3.5,0)
            (4.5,-1.25) -- (4.5,0)
            (3.5,-2.85) -- (3.5,-2.25)
            (0.5,1.75) -- (0.5,-3.5)
            (0.5,-3.5) arc (-180:0:2 and 0.5)
            (4.5,-3.5) -- (4.5,-2.25)
            (5.5,-0.75) -- (5.5,0)
            (3.5,1) -- (3.5,1.75)
            (5.5,1) -- (5.5,1.75);
        \fill (2.5,-4) circle (2pt);
        \node[scale=0.75,anchor=north] at (3.5,-2.85) {$|0\rangle^{\otimes 2s}$};
        \node[scale=0.75,anchor=north] at (2.5,-4) {$|\Psi^+\rangle^{\otimes n_L}$};
        \node[scale=0.75,anchor=north] at (5.5,-0.75) {$|0\rangle^{\otimes a}$};
        \node[scale=0.75,anchor=south] at (0.5,1.75) {$L$};
        \node[scale=0.75,anchor=south] at (5.5,1.75) {$R$};
        \node[scale=0.75,anchor=south] at (3.5,1.75) {$\langle0|^{\otimes 2s}$};
    \end{tikzpicture}
    }} \: .
\end{equation}
We see then that
\begin{align}
    V_{R'\rightarrow R} = \bra{0}^{\otimes 2s} U_{R'A}U_L^T  \ket{0}^{\otimes a}\ket{0}^{\otimes 2s} \: .
\end{align}
Thus the amount of post-selection is set by the number of spanning gates.
In the example of figure \ref{fig:refoliation}, this construction of $V_{R'\to R}$ takes the exact same form as that produced by the spanning gate refoliation.\footnote{We have not proven the spanning gate refoliation and teleportation procedures always yield the same projective tensor network, although we believe this is the case.}

For many circuits $U_{LR}$, these refoliation techniques are not guaranteed to be the most efficient and can even have a larger projective cost than the naive approach in (\ref{eq:naive}). 
In the example of figure \ref{fig:refoliation}, the naive construction has a projective cost of 4, while the horizontal refoliation has a projective cost of 8. Here, the spanning gate refoliation is the most efficient, with a projective cost of 2.

\subsection{Gate dependence of projective cost}\label{sec:finercostsaspects}

The above refoliation constructions of $V_{R'\to R}$ took advantage of a circuit decomposition of the state preparation unitary, but made no assumptions about the gates appearing in the circuit.
Here, we find that particular choices of these gates can further reduce the projective cost in each construction.

In figure \ref{fig:transform}, we showed that our first refoliation of a unitary circuit resulted in a transformation of the individual gates requiring at most 2 qubits of post-selection per gate. 
However, there exist unitary gates for which these transformations produce another unitary. 
For example, gates that are perfect tensors \cite{pastawski_holographic_2015} -- which are unitary when interpreted as maps from any half of the subsystems to any other half -- would require no post-selection in the transformation in figure \ref{fig:transform}. 
Therefore, if all gates in a brickwork model like figure \ref{fig:refoliation} were perfect tensors, this refoliation would only have projections coming from those input maximally entangled states which are reinterpreted as projections.
Thus the projective cost in this case is proportional, at worst, to the width of the circuit. 
In the case of a narrow but deep circuit comprised of such perfect tensors, this refoliation would have a lower projective cost than the spanning gate refoliation.

Likewise, certain gate choices can reduce the projective cost in the spanning gate refoliation. 
Consider a CNOT gate between two qubits. 
In the teleportation interpretation of this refoliation, we can express any gate as two product unitaries acting separately on the input qubits along with some ancilla, plus 4 qubits of post-selection.
This teleportation procedure does not exploit the fact that this is the CNOT gate in particular --- it succeeds for any two qubit gate using the same number of projections. 
For the more structured example of the CNOT gate we can find a more efficient construction. 
To do this, insert a third qubit to mediate the CNOT gate between the two qubits:
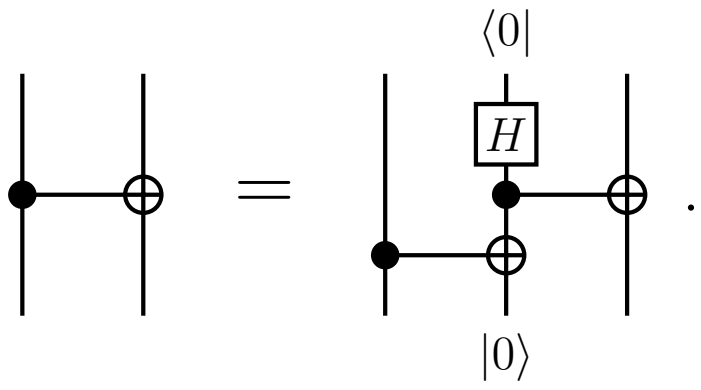
\begin{equation}
    \vcenter{\hbox{
    \begin{tikzpicture}[thick,scale=0.8]
        \draw
            (0,0) -- (0,2)
            (1,0) -- (1,2)
            (0,1) -- (1.15,1);
        \draw[fill=black] (0,1) circle (0.1);
        \draw (1,1) circle (0.15);
        \node[scale=1.25] at (2,1) {$=$};
        \draw
            (3,0) -- (3,2)
            (4,0) -- (4,2)
            (5,0) -- (5,2)
            (3,0.5) -- (4.15,0.5)
            (4,1) -- (5.15,1);
        \draw[fill=black] (3,0.5) circle (0.1);
        \draw (4,0.5) circle (0.15);
        \draw[fill=black] (4,1) circle (0.1);
        \draw (5,1) circle (0.15);
        \draw[fill=white] (3.75,1.25) rectangle (4.25,1.75);
        \node[scale=0.75] at (4,1.5) {$H$};
        \node[scale=0.75,anchor=north] at (4,0) {$\ket{0}$};
        \node[scale=0.75,anchor=south] at (4,2) {$\bra{0}$};
    \end{tikzpicture}
    }} \: .
\end{equation}
By bending the middle qubit up, we can instead use an entangled pair to mediate the gate:
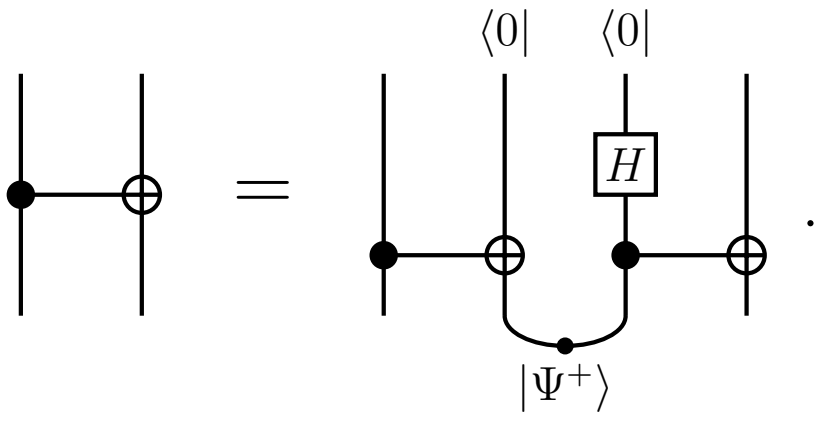
\begin{equation}
    \vcenter{\hbox{
    \begin{tikzpicture}[thick,scale=0.8]
        \draw
            (0,0) -- (0,2)
            (1,0) -- (1,2)
            (0,1) -- (1.15,1);
        \draw[fill=black] (0,1) circle (0.1);
        \draw (1,1) circle (0.15);
        \node[scale=1.25] at (2,1) {$=$};
        \draw
            (3,0) -- (3,2)
            (4,2) -- (4,0) 
            (4,0) arc (-180:0:0.5 and 0.25)
            (5,0) -- (5,2)
            (6,0) -- (6,2)
            (3,0.5) -- (4.15,0.5)
            (5,0.5) -- (6.15,0.5);
        \fill (4.5,-0.25) circle (2pt);
        \draw[fill=black] (3,0.5) circle (0.1);
        \draw (4,0.5) circle (0.15);
        \draw[fill=black] (5,0.5) circle (0.1);
        \draw (6,0.5) circle (0.15);
        \draw[fill=white] (4.75,1) rectangle (5.25,1.5);
        \node[scale=0.75] at (5,1.25) {$H$};
        \node[scale=0.75,anchor=south] at (4,2) {$\bra{0}$};
        \node[scale=0.75,anchor=south] at (5,2) {$\bra{0}$};
        \node[scale=0.75,anchor=north] at (4.5,-0.25) {$|\Psi^+\rangle$};
    \end{tikzpicture}
    }} \: .
\end{equation}
Now the spanning CNOT gate can be performed by acting independently on $L$ and $R$ by sharing an entangled pair. 
Here we find that only 2 qubits of post-selection are required, half of what was required in the generic teleportation scheme. 
In fact, this trick works for any single qubit controlled unitary:
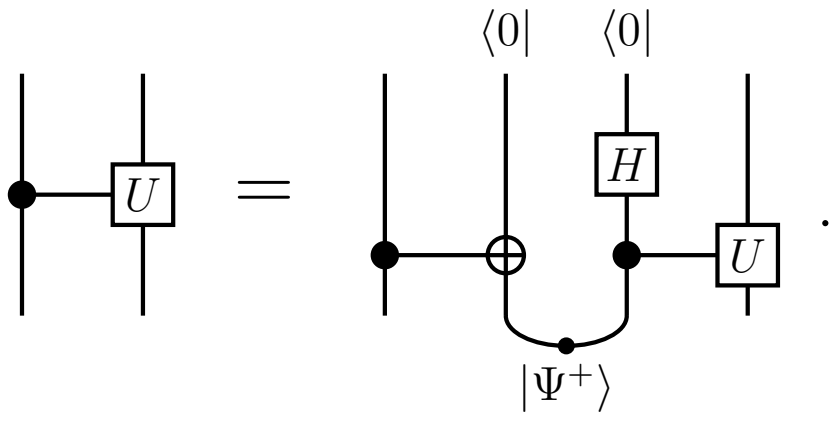
\begin{equation}
    \vcenter{\hbox{
    \begin{tikzpicture}[thick,scale=0.8]
        \draw
            (0,0) -- (0,2)
            (1,0) -- (1,2)
            (0,1) -- (1.15,1);
        \draw[fill=black] (0,1) circle (0.1);
        \draw[fill=white] (0.75,0.75) rectangle (1.25,1.25);
        \node[scale=0.75] at (1,1) {$U$};
        \node[scale=1.25] at (2,1) {$=$};
        \draw
            (3,0) -- (3,2)
            (4,2) -- (4,0) 
            (4,0) arc (-180:0:0.5 and 0.25)
            (5,0) -- (5,2)
            (6,0) -- (6,2)
            (3,0.5) -- (4.15,0.5)
            (5,0.5) -- (6.15,0.5);
        \fill (4.5,-0.25) circle (2pt);
        \draw[fill=black] (3,0.5) circle (0.1);
        \draw (4,0.5) circle (0.15);
        \draw[fill=black] (5,0.5) circle (0.1);
        \draw[fill=white] (5.75,0.25) rectangle (6.25,0.75);
        \node[scale=0.75] at (6,0.5) {$U$};
        \draw[fill=white] (4.75,1) rectangle (5.25,1.5);
        \node[scale=0.75] at (5,1.25) {$H$};
        \node[scale=0.75,anchor=south] at (4,2) {$\bra{0}$};
        \node[scale=0.75,anchor=south] at (5,2) {$\bra{0}$};
        \node[scale=0.75,anchor=north] at (4.5,-0.25) {$|\Psi^+\rangle$};
    \end{tikzpicture}
    }} \: .
\end{equation}
This observation emphasizes that structure in the state preparation unitary going beyond its circuit decomposition may be relevant to its projective cost. 

It seems to be a difficult problem to understand the minimal number of projections needed to construct $| \Psi^V \rangle$ from a projective tensor network.
Indeed, none of the methods we give here --- the naive method or either refoliation method --- can be optimal, as we have seen example states where each of these methods returns a lower cost than the other two: 
For a fully unstructured unitary the naive method beats both refoliations.
For a narrow but deep circuit built from perfect tensors, the horizontal refoliation beats the spanning gate refoliation and the naive method. 
For the specific example of figure \ref{fig:refoliation}, the spanning gate refoliation beats the naive method and horizontal refoliation. 

\section{Discussion}

In this work we have discussed several methods of bounding the complexity of a unitary, starting from the properties of its associated Choi state. 
For Choi states with appropriate structure, we find that the associated unitary is low complexity: low-magic Choi states, or Choi states that can be transformed into tensor networks with a small number of projections, yield efficient unitaries. 

The complexity of Choi unitaries is a central problem at the interface of quantum complexity and quantum gravity. 
For black hole decoding, we learn that low-magic (and strongly scrambled) black holes are easy to decode. 
For the python's lunch problem, we learn that low-magic boundary states (with flat entanglement spectrum) cannot be dual to a lunch. 
As well, the Choi problem is related to various primitives in quantum cryptography. 
As a consequence, our magic-based bound places lower bounds on the $T$-count needed to compute a one-way permutation. 
Further, it suggests studying magic requirements in quantum cryptography more broadly, while previous considerations seem limited (but see \cite{speelman2015instantaneous, ananth2024unclonable}). 

Recall that in our magic upper bound on the Choi problem, it is the magic (measured by the nullity) of the bipartite state that upper bounds the complexity of the one-sided isometry. 
This suggests large magic states are generic in holography: given a boundary state, that state must have large magic whenever there exists a choice of subregion of the boundary which contains a lunch. 
For example, in the vacuum state of CFT$_2$, subregions consisting of multiple intervals contain a lunch whenever they have a connected entanglement wedge. 
Thus we should conclude by this argument that the vacuum state contains large magic.

Magic has already been argued to be an important ingredient in describing holographic states, see e.g.~  \cite{cao2025gravitational, cao2024nontrivialareaoperatorsrequire}, and quantum field theory states more broadly \cite{white_conformal_2021, Benedetti:2026mfy, Shaposhnik:2026opq}. We note however that in the holographic context, its role has mainly been discussed in the context of \textit{non-local} magic, i.e. magic that cannot be removed through local unitaries acting on a bipartite state. 
In contrast, the results presented in this work are framed in terms of the Choi problem, meaning that the boundary states of interest are maximally entangled (i.e. have a flat entanglement spectrum) and hence can only contain local magic.\footnote{This also suggests that our findings are most applicable to fixed area states in quantum gravity, as opposed to generic semi-classical states \cite{Akers:2018fow, Dong:2018seb}.} The complexity of decoding more general holographic states with non-flat entanglement spectra (e.g. states with a backreacted geometry \cite{cao2025gravitational}) would be better described by the Uhlmann problem \cite{bostanci2023unitary}.

One intriguing output of our investigation into the complexity of a Choi state and its corresponding unitary is a suggestive relation between two well-studied appearances of complexity in the context of AdS/CFT. 
The complexity of a holographic state has been conjectured to fix the volume, action, or similar extensive bulk quantity \cite{Susskind:2014rva, Stanford:2014jda, Brown:2015bva, Brown:2015lvg, Couch:2016exn, Belin:2021bga, Belin:2022xmt}.
When our Choi state is a holographic state, the state preparation complexity we have studied here would then be related to this corresponding bulk quantity. 
Meanwhile, the second well-studied notion of complexity in holography is the reconstruction complexity, which is conjectured to be described geometrically in the bulk by the area difference $\Delta A_{PL}$. 
In both refoliation procedures for moving from the boundary circuit to the bulk tensor network, the number of projections $m$ is upper bounded by the gate complexity of the boundary state, so $m\leq \mathcal{C}_\psi$. 
This then gives
\begin{align}
    \mathcal{C}_{\text{PL}} \sim 2^{m/2} \leq 2^{\mathcal{C}_\psi/2} \: .
\end{align}
On the right, $C_\psi$ means the circuit complexity of the entire boundary state.
On the left, $C_{PL}$ means the complexity of recovery from any lunch which can be constructed by choosing subregions of that state, for instance the lunch with the largest reconstruction complexity among all possible choices. 
This relates the two notions of complexity studied in holography. 
It would be interesting to study the above inequality in terms of the believed geometrical duals of each directly from a bulk perspective, understand if this inequality can be verified, and if so for which bulk duals of $\mathcal{C}_{\psi}$ the above can hold. 

\vspace{0.2cm}
\noindent \textbf{Acknowledgements:} We thank Uma Girish, Natalie Parham, and Henry Yuen for early discussions which led to this project.
Research at Perimeter Institute is supported in part by the Government of Canada through the Department of Innovation, Science and Economic Development and by the Province of Ontario through the Ministry of Colleges and Universities.

Claude Opus 5.5 was used to modify tikz figures, to search the literature, and to assist with the extension of the proof of theorem \ref{thm:nullityandunitarycomplexity} to the case of $n_L\leq n_R$ given in the appendix.   

\appendix

\section{Extension of the magic upper bound to \texorpdfstring{$n_L\leq n_R$}{TEXT}}\label{sec:extension}

Given a state $\ket{\Psi^V}_{LR}=V_{R'\rightarrow R}\ket{\Psi^+}_{LR'}$, we define the stabilizer subgroup
\begin{align}
    G(\Psi^V) = \{P_L\otimes Q_R: P_L\otimes Q_R\ket{\Psi^V}=\ket{\Psi^V}\}.
\end{align}
For the isometry $V_{R'\rightarrow R}$, we define the stabilizer subgroup, 
\begin{align}
    G(V)=\{P_{R'}: P_{R'} \in \mathcal{P}_{n_{R'}}, \exists Q_R\in \mathcal{P}_{n_R}, V_{R'\rightarrow R}P_{R'}V^\dagger_{R'\rightarrow R} = Q_R\} 
\end{align}
We are interested in relating the sizes of $G(V)$ and $G(\Psi^V)$. 

In the case where $n_L=n_R$, as in the main text, we found that $|G(V)|=|G(\Psi^V)|$.
However with $n_L<n_R$, we could have multiple stabilizers of $\ket{\Psi^V}$ correspond to a single element of $G(V)$. 
To see why, suppose we had an isometry defined by a Clifford unitary $C$, $V_{R'\rightarrow R}=C_{R'E\rightarrow R}\ket{0}_E$. 
Then, acting on $\ket{\Psi^V}$ with $P_L\otimes Q_R$, previously this mapped to a unique pair of Pauli's such that $VP^T=QV$. 
Now though this isn't unique --- any part of $Q$ that conjugates to a $Z$ or $I$ on the ancilla will look the same so far as the conjugation relation of $V$ goes. 

To relate $G(\Psi^V)$ and $G(V)$ in this more general case we will need to characterize and control the size of the Pauli's that act identically on the output of $V$. 
To do this, define the group, 
\begin{align}
    \mathcal{S}(V)=\{Q:Q\in \mathcal{P}_{n_R}, Q_RV_{R'\rightarrow R}=V_{R'\rightarrow R}\}. 
\end{align}
This is the group of Pauli's that stabilize the full output space of $V$. 
This definition leads to the following lemma.

\begin{lemma}
    Given an isometry $V_{R'\rightarrow R}$, the stabilizer dimension of the Choi state of $V$ is related to the stabilizer dimension of $V$ by: $|G(\Psi^V)|= |G(V)|\cdot |\mathcal{S}|$. 
\end{lemma}

\begin{proof}
Let $P_L\otimes Q_R$ be a Pauli string which stabilizes the Choi state, 
\begin{align}
    (P_L\otimes Q_R)\ket{\Psi^V}_{LR} = \ket{\Psi^V}_{LR} \: .
\end{align}
Using that $|\Psi^V \rangle =\id_L\otimes V_{R'\rightarrow R}\ket{\Psi^+}_{LR}$, we have
\begin{align}
    (P_L\otimes Q_RV_{R'\rightarrow R})\ket{\Psi^+}_{LR'} = (\id_L\otimes V_{R'\rightarrow R})\ket{\Psi^+}_{LR'} \: ,
\end{align}
and, using the transpose trick, this is
\begin{align}
    (\id_L\otimes Q_RV_{R'\rightarrow R}P^T_{R'})\ket{\Psi^+}_{LR'} = (\id_L\otimes V_{R'\rightarrow R})\ket{\Psi^+}_{LR'}. 
\end{align}
so then
\begin{align}
    Q_RV_{R'\rightarrow R}P^T_{R'} = V_{R'\rightarrow R}.
\end{align}
This also gives, using $V^\dagger V=I$,
\begin{align}
    V^\dagger_{R'\rightarrow R}Q_R V_{R'\rightarrow R} = P^*_L.
\end{align}
This shows that the choice of $Q$ determines $P$. 
This means $|G(\Psi^V)|$ is set by counting the number of $Q$'s on the right that can be part of stabilizers of $\Psi^V$. 

Lets suppose $Q, Q'$ lead to the same $P$. 
Then $QV=VP$, $Q'V=VP$, so
\begin{align}
    QV=Q'V \Rightarrow (Q')^\dagger Q V=V
\end{align}
so then $(Q')^\dagger Q\in \mathcal{S}$.
So then, given one $Q$ with $QV=VP$, every other $Q'$ such that $Q'V=VP$ satisfies $Q'=QS$, so the set of $Q$'s that lead to a given $P$ has size $|\mathcal{S}|$. 
Thus the number of distinct $P$'s on the left is the number of $Q$'s (which is $|G(V)|$) times the number of $S$'s, which is $|\mathcal{S}|$, so then $|G(V)||\mathcal{S}|=|G(\Psi^V)|$, which is the claimed relation.
\end{proof}

We can use some simple observations about $\mathcal{S}$ and $G(V)$ to understand this result a bit better. 
First, notice that $\mathcal{S}$ stabilizes the output space of $V$, which is at least $2^{n_L}$ dimensional since $V$ is isometric. 
$\mathcal{S}$ is meanwhile acting on a space of dimension $2^{n_R}$, and the size of this space will go down by $1/2$ each time we add an element to $\mathcal{S}$. 
Thus we can have at most $n_R-n_L$ elements in $\mathcal{S}$. 
We define $s=\log |\mathcal{S}|$, so then we have
\begin{align}
    s\leq n_R-n_L.
\end{align}
Next let us look at $G(V)$. 
Define $g=\log |G(V)|$. 
Since this is defined as a subgroup of the Pauli's acting on $L$, this consists of at most $2^{2n_L}$ elements, so
\begin{align}
    g\leq 2n_L.
\end{align}
Lets now look at the nullities of $\ket{\Psi^V}$ and $G(V)$, which we define as
\begin{align}
    \nu(\Psi^V)&=n_L+n_R-\log |G(\Psi^V)|,\nonumber \\
    \nu(V)&=2n_L-\log |G(V)|.
\end{align} 
The lemma above says that
\begin{align}
    \log |G(\Psi^V)|=s+g
\end{align}
subtracting both sides from $n_L+n_R$, this rearranges to
\begin{align}
    \nu(\Psi^V)=(n_R-n_L-s) + \nu(V).
\end{align}
Since $s\leq n_R-n_L$, note that the first term goes away when $n_L=n_R$, so that this reduces to the earlier result. 

Next, we show that the effect described earlier leading to the discrepancy between $|G(V)|$ and $|G(\Psi^V)|$ is in some sense the only origin of this discrepancy: up to a Clifford, $V_{R'\rightarrow R}$ is an isometry into $n_R-s\geq n_L$ qubits, plus the addition of $s$ ancilla qubits.  

\begin{lemma}
    There exists a Clifford $E_R$ such that $V_{R'\rightarrow R}=E_R^\dagger(\ket{0}^{\otimes s}\otimes V'_{R'\rightarrow \tilde{R}})$, where $n_{\tilde{R}}=n_R-s$ and $V'_{R'\rightarrow \tilde{R}}$ is an isometry. 
\end{lemma}
\begin{proof}
By lemma \ref{lemma:diagonalizerClifford} there exists a Clifford $E$ such that the group $E^\dagger \mathcal{S}E$ is generated by single qubit Pauli's. 
Since all the elements of $\mathcal{S}$ commute, these will be single qubit Pauli's all living on separate qubits, and we can take them to all be $Z$ operators. 
Thus $E^\dagger \mathcal{S}E=\langle Z_1, ...,Z_s\rangle$.

Now consider the operator $E^\dagger V$. 
We have that, for any $i\in[s]$, 
\begin{align}
    Z_iE^\dagger V=E^\dagger (E Z_iE^\dagger )V=E^\dagger SV=E^\dagger V
\end{align}
for some $S\in \mathcal{S}$, so $Z_iE^\dagger V\ket{\psi}=E^\dagger V\ket{\psi}$ for all $i\in[s]$, and for every state $\ket{\psi}$. 
To be stabilized by these $Z_i$, we must have that the first $s$ qubits are just the $\ket{0}$ states, so $E^\dagger V\ket{\psi}=\ket{0}^{\otimes s}\otimes V'\ket{\psi}$. 
Since this is true for every $\psi$, we conclude that
\begin{align}
    E^\dagger V=\ket{0}^{\otimes s}\otimes V'
\end{align}
as claimed. 
\end{proof}

The Clifford $E$ effectively separates out (moves to the first $s$ qubits) the part of any stabilizer $Q_R$ that is in $\mathcal{S}$.
We claim that the remaining isometry, $V'$, has a unique mapping between stabilizers on the output and input.  
This is similar to the properties of $V$ when we had $n_L=n_R$, so establishing this will help us re-prove the theorem in this more general case. 

\begin{lemma}
    For each $P$ such that $VP=QV$, $Q\in \mathcal{P}_{n_R}$, there is a unique $Q'$ fixed by $P$ such that $Q'V'=V'P$.
\end{lemma}

\begin{proof}
    Consider $Q,P$ Pauli's such that $QV=VP$. Let $S\in \mathcal{S}(V)$. Then $SQV=SVP=VP=QV$, so then $Q^\dagger SQV=V$. 
    If $Q,S$ anticommute, then $Q^\dagger SQV=-Q^\dagger QSV=-SV=-V$, so we must have that $Q,S$ commute. 
    Since $Q$ commutes with everything in $\mathcal{S}(V)$, and $E\mathcal{S}(V)E^\dagger$ contains every $Z_i$, $i\in [s]$, we get that $EQE^\dagger$ commutes with every $Z_i$, so must consist of $I$ or $Z$ Pauli's on the first $s$ qubits. 
    We write $EQE^\dagger = Z_T\otimes Q'$ where $Z_T$ is a $Z$-type Pauli string. 

    Now consider $EQE^\dagger (EV)=EVP=\ket{0}^{\otimes s}\otimes V'$ but also 
    \begin{align}
        EQE^\dagger (EV)&=Z_T\otimes Q'(EV) \nonumber \\
        &=Z_T\otimes Q'(\ket{0}^{\otimes s}\otimes V') \nonumber \\
        &=(-1)^{f(Q)}\ket{0}^{\otimes s}\otimes Q'V'.
    \end{align} 
    Comparing these, we have that $\ket{0}^{\otimes s}\otimes V'P= (-1)^{f(Q)}\ket{0}^{\otimes s}\otimes Q'V'$.
    Since this has to be true for all $Q$ associated with this $P$, it must be that the phase is actually independent of $Q$ and depends only on $P$, i.e. for every such $Q$ we have that $Z_T\ket{0}^{\otimes s}=(-1)^{c}\ket{0}^{\otimes s}$ for the same $c$. 
    Thus we redefine $Q'$ to include the phase, so that $\ket{0}^{\otimes s}\otimes V'P= \ket{0}^{\otimes s}\otimes Q'V'$. 
    Then we conclude that $Q'V'=V'P$.
    Thus given $Q,P$ Pauli's such that $QV=VP$, there exists a $Q'$ such that $Q'V'=V'P$. 

    It remains to show that $Q'$ is unique. 
    Recall that every $Q,\tilde{Q}$ such that $QV=VP$ and $\tilde{Q}V=VP$ are related by an element of $\mathcal{S}$, $\tilde{Q}=QS$.
    But then this means 
    \begin{align}
        E\tilde{Q}E^\dagger &=E(QS)E^\dagger \nonumber \\
        &=(EQE^\dagger) (ESE^\dagger) \nonumber \\
        &=(Z_T\otimes Q')(\tilde{Z}_T\otimes I) \nonumber \\
        &=Z'_T\otimes Q'
    \end{align}
    That is, any two $\tilde{Q}$, $Q$ associated with the same $P$ differ only in the $Z$-type Pauli string, but have the same Pauli $Q'$. 
    Thus for each $P$, there is just one $Q'$ such that $Q'V'=V'P$. 
\end{proof}

We define the map $\phi:\mathcal{P}_{n_L}\rightarrow \mathcal{P}_{n_{\tilde{R}}}$ by $V'P=\phi(P)V'$. 
By the above lemma, this uniquely defines $\phi(P)$. 

\begin{lemma}
    The map $\phi$ from $G(V)$ to its image is an isomorphism.
\end{lemma}
\begin{proof}
    The last lemma shows $\phi$ is injective. 
    It is surjective by construction, since we define it as a map to its image.
    To see it is a homomorphism, Consider $\phi(P_1P_2)$, which satsifies,
    \begin{align}
        V'(P_1P_2)=\phi(P_1P_2)V'.
    \end{align}
    But then also
    \begin{align}
        (V'P_1)P_2=\phi(P_1)V'P_2=\phi(P_1)\phi(P_2)V'
    \end{align}
    so then
    \begin{align}
        \phi(P_1P_2)V'=\phi(P_1)\phi(P_2)V'
    \end{align}
    Then by injectivity, we have that $\phi(P_1P_2)=\phi(P_1)\phi(P_2)$, as needed. 
\end{proof}

Now that we understand the stabilizer structure of $V'$, we can decompose it into a Clifford part and a generic part. 
Combining this with the decomposition of $V$ into $V'$ and adding ancilla, we arrive at the following lemma. 

\begin{lemma}
    The isometry $V_{R'\rightarrow R}$ has the form
    \begin{align}
        V=E^\dagger\left(\ket{0}^{\otimes s}\otimes CD^\dagger(I_K\otimes u_{\bar{K}})D \right)
    \end{align}
    where $C,D,E$ are Clifford, $K$ consists of $|K|$ qubits with $|K|\geq g-n_L$, and $u$ is an isometry from $a=n_L-|K|$ qubits to $\nu(\Psi^V)$ qubits. 
\end{lemma}
\begin{proof}
    Any isomorphism between Pauli subgroups can be realized as a Clifford unitary.\footnote{This fact is commonly used in somewhat different forms but we have not seen it written this way explicitly. If follows, for example, from lemma \ref{lemma:diagonalizerClifford}: Map generators of both subgroups using Cliffords to single qubit Pauli's, choosing specifically $X$ and $Z$ Pauli's, then use lemma that the groups are isomorphic to see that they must map to the same set of single qubit Pauli's. Then use one Clifford along with the inverse of the other to map between the subgroups.}
    Using this, we can find a Clifford unitary $C$ such that
    \begin{align}
        C(P\otimes I)C^\dagger = \phi(P).
    \end{align}
    Define $W'=C^\dagger V'$. Then
    \begin{align}
        (P\otimes I)W'=W'P.
    \end{align}
    Now choose another Clifford $D$ that takes the generators of $G(V)$ to single qubit unitaries. 
    Since there are $g=\log|G(V)|$ generators, and $n_L$ qubits being acted on, at least $g-n_L$ qubits must have both $X$ and $Z$ generators. 
    Then, we get that
    \begin{align}
        W''=DW'D^\dagger
    \end{align}
    must commute with every Pauli on a set of qubits we label $K$, with $|K|\geq g-n_L$, and hence $W''=I_K\otimes u_{\bar{K}}$, so then
    \begin{align}
        I_K\otimes u_{\bar{K}} = DW'D^\dagger = D(C^\dagger V')D^\dagger
    \end{align}
    so that
    \begin{align}
        V'= CD^\dagger (I_K\otimes u_{\bar{K}})D
    \end{align}
    and then using $V=E^\dagger(\ket{0}^{\otimes s}\otimes V')$
    \begin{align}
        V=E^\dagger\left(\ket{0}^{\otimes s}\otimes CD^\dagger(I_K\otimes u_{\bar{K}})D \right)
    \end{align}
    as claimed. 
\end{proof}

Given this form of $V$, we can now upper bound its complexity. 

\begin{theorem}\label{thm:nullityandunitarycomplexity-uneven}
    Suppose that the Choi state of an isometry $V_{R'\rightarrow R}$, $|\Psi^V \rangle_{LR}=\mathcal{I}_L\otimes V_{R'\rightarrow R}\ket{\Psi^+}_{LR'}$ has stabilizer dimension at least $2^{n_L+n_R-t}$, which follows in particular if it can be prepared using a Clifford+$T$ circuit with $T$-count $t$. 
    Then, implementing $V$ to within diamond norm error $\epsilon$ has complexity at most $O\left(\frac{n_R^2}{\log n_R}\right)+O\left(4^\nu\nu \log^c(1/\epsilon)\right)$, with $c$ a constant.
\end{theorem}

\begin{proof}
    The proof is essentially the same as in theorem \ref{thm:nullityandunitarycomplexity} of the main text: the Clifford components contribute the $O(n_R^2/\log(n_R))$ term, while standard circuit upper bounds plus Solovay-Kitaev shows that the isometry $u_{\bar{K}}$, which maps to at most $\nu=\nu(\Psi^V)$ qubits has complexity at most $O\left(4^\nu\nu \log^c(1/\epsilon)\right)$.
\end{proof}

\bibliographystyle{unsrtnat}
\bibliography{biblio}

@article{cao2024nontrivialareaoperatorsrequire,
      title={Non-trivial area operators require non-local magic}, 
      author={ChunJun Cao},
      journal={Journal of High Energy Physics},
      volume={2024},
      number={11},
      pages={105},
      year={2024},
      eprint={2306.14996},
      archivePrefix={arXiv},
      primaryClass={hep-th},
      doi={10.1007/JHEP11(2024)105},
      url={https://doi.org/10.1007/JHEP11(2024)105},
}

@article{speelman2015instantaneous,
  title={Instantaneous non-local computation of low {T}-depth quantum circuits},
  author={Speelman, Florian},
  journal={arXiv preprint arXiv:1511.02839},
  year={2015},
  doi={10.48550/arXiv.1511.02839}
}

@inproceedings{ananth2024unclonable,
  title={Unclonable secret sharing},
  author={Ananth, Prabhanjan and Goyal, Vipul and Liu, Jiahui and Liu, Qipeng},
  booktitle={International Conference on the Theory and Application of Cryptology and Information Security},
  pages={129--157},
  year={2024},
  organization={Springer}
}

@article{beverland2020lower,
  title={Lower bounds on the non-Clifford resources for quantum computations},
  author={Beverland, Michael and Campbell, Earl and Howard, Mark and Kliuchnikov, Vadym},
  journal={Quantum Science and Technology},
  volume={5},
  number={3},
  pages={035009},
  year={2020},
  publisher={IOP Publishing},
  doi={10.1088/2058-9565/ab8963}
}

@article{aaronson2004improved,
  title={Improved simulation of stabilizer circuits},
  author={Aaronson, Scott and Gottesman, Daniel},
  journal={Physical Review A—Atomic, Molecular, and Optical Physics},
  volume={70},
  number={5},
  pages={052328},
  year={2004},
  publisher={APS},
  doi={10.1103/PhysRevA.70.052328}
}

@article{leone2024learning,
  title={Learning efficient decoders for quasichaotic quantum scramblers},
  author={Leone, Lorenzo and Oliviero, Salvatore FE and Lloyd, Seth and Hamma, Alioscia},
  journal={Physical Review A},
  volume={109},
  number={2},
  pages={022429},
  year={2024},
  publisher={APS},
  doi={10.1103/PhysRevA.109.022429}
}

@article{yoshida2017efficient,
  title={Efficient decoding for the {H}ayden-{P}reskill protocol},
  author={Yoshida, Beni and Kitaev, Alexei},
  journal={arXiv preprint arXiv:1710.03363},
  year={2017},
  doi={10.48550/arXiv.1710.03363}
}

@article{brown2020python,
  title={The Python’s Lunch: geometric obstructions to decoding {H}awking radiation},
  author={Brown, Adam R and Gharibyan, Hrant and Penington, Geoff and Susskind, Leonard},
  journal={Journal of High Energy Physics},
  volume={2020},
  number={8},
  pages={121},
  year={2020},
  publisher={Springer},
  doi={10.1007/JHEP08(2020)121}
}

@article{brakerski2022computational,
  title={On the computational hardness needed for quantum cryptography},
  author={Brakerski, Zvika and Canetti, Ran and Qian, Luowen},
  journal={arXiv preprint arXiv:2209.04101},
  year={2022},
  doi={10.48550/arXiv.2209.04101}
}

@inproceedings{brakerski2023black,
  title={Black-hole radiation decoding is quantum cryptography},
  author={Brakerski, Zvika},
  booktitle={Annual International Cryptology Conference},
  pages={37--65},
  year={2023},
  organization={Springer}
}

@article{bostanci2023unitary,
  title = {Unitary complexity and the Uhlmann transformation problem},
  author = {Bostanci, John and Efron, Yuval and Metger, Tony and Poremba, Alexander and Qian, Luowen and Yuen, Henry},
  journal = {arXiv preprint arXiv:2306.13073},
  year = {2023},
  doi={10.48550/arXiv.2306.13073}
}

@article{aaronson2016complexity,
  title = {The complexity of quantum states and transformations: from quantum money to black holes},
  author = {Aaronson, Scott},
  journal = {arXiv preprint arXiv:1607.05256},
  year = {2016},
  doi={10.48550/arXiv.1607.05256}
}

@article{kim2020ghost,
  title = {The ghost in the radiation: Robust encodings of the black hole interior},
  author = {Kim, Isaac and Tang, Eugene and Preskill, John},
  journal = {Journal of High Energy Physics},
  volume = {2020},
  number = {6},
  pages = {1--65},
  year = {2020},
  publisher = {Springer},
  doi={10.1007/JHEP06(2020)031}
}

@article{hayden2007black,
  title = {Black holes as mirrors: quantum information in random subsystems},
  author = {Hayden, Patrick and Preskill, John},
  journal = {Journal of high energy physics},
  volume = {2007},
  number = {09},
  pages = {120--120},
  year = {2007},
  doi={10.1088/1126-6708/2007/09/120}
}

@article{harlow2013quantum,
  title = {Quantum computation vs. firewalls},
  author = {Harlow, Daniel and Hayden, Patrick},
  journal = {Journal of High Energy Physics},
  volume = {2013},
  number = {6},
  pages = {85},
  year = {2013},
  publisher = {Springer},
  doi={10.1007/JHEP06(2013)085}
}

@article{Engelhardt:2021qjs,
    author = "Engelhardt, Netta and Penington, Geoff and Shahbazi-Moghaddam, Arvin",
    title = "{Finding pythons in unexpected places}",
    eprint = "2105.09316",
    archivePrefix = "arXiv",
    primaryClass = "hep-th",
    doi = "10.1088/1361-6382/ac3e75",
    journal = "Class. Quant. Grav.",
    volume = "39",
    number = "9",
    pages = "094002",
    year = "2022"
}

@article{Engelhardt:2023bpv,
    author = "Engelhardt, Netta and Penington, Geoff and Shahbazi-Moghaddam, Arvin",
    title = "{Twice upon a time: timelike-separated quantum extremal surfaces}",
    eprint = "2308.16226",
    archivePrefix = "arXiv",
    primaryClass = "hep-th",
    doi = "10.1007/JHEP01(2024)033",
    journal = "JHEP",
    volume = "01",
    pages = "033",
    year = "2024"
}

@article{bouland2019computational,
  title = {Computational pseudorandomness, the wormhole growth paradox, and constraints on the {AdS/CFT} duality},
  author = {Bouland, Adam and Fefferman, Bill and Vazirani, Umesh},
  journal = {arXiv preprint arXiv:1910.14646},
  year = {2019},
  doi={10.48550/arXiv.1910.14646}
}

@article{yoshida2021recovery,
  title={Recovery algorithms for clifford Hayden-Preskill problem},
  author={Yoshida, Beni},
  journal={arXiv preprint arXiv:2106.15628},
  year={2021},
  doi={10.48550/arXiv.2106.15628}
}

@book{nielsen2000quantum,
  title = {Quantum computation and quantum information},
  author = {Nielsen, Michael A and Chuang, Isaac L and others},
  volume = {1},
  year = {2000},
  publisher = {Cambridge university press, Cambridge},
}

@inproceedings{shende2005synthesis,
  title={Synthesis of quantum logic circuits},
  author={Shende, Vivek V and Bullock, Stephen S and Markov, Igor L},
  booktitle={Proceedings of the 2005 Asia and South Pacific Design Automation Conference},
  pages={272--275},
  year={2005}
}

@book{applebaum2013cryptography,
  title={Cryptography in constant parallel time},
  author={Applebaum, Benny},
  year={2013},
  publisher={Springer Science \& Business Media}
}

@article{bozanic2027scrambled,
  title={Scrambled black holes are exactly the {C}hoi problem},
  author={Bozanic, Lana and Higginbotham, Kenneth and May, Alex and Waddell, Chris},
  journal={to appear},
  year={2027}
}

@article{may2024cryptographic,
    author = "May, Alex and Pasterski, Sabrina and Waddell, Chris and Xu, Michelle",
    title = "{Cryptographic tests of the python{\textquoteright}s lunch conjecture}",
    eprint = "2411.10527",
    archivePrefix = "arXiv",
    primaryClass = "hep-th",
    doi = "10.21468/SciPostPhys.19.4.084",
    journal = "SciPost Phys.",
    volume = "19",
    number = "4",
    pages = "084",
    year = "2025"
}

@article{czech2012gravity,
  title = {The gravity dual of a density matrix},
  author = {Czech, Bart{\l}omiej and Karczmarek, Joanna L and Nogueira, Fernando and Van Raamsdonk, Mark},
  journal = {Classical and Quantum Gravity},
  volume = {29},
  number = {15},
  pages = {155009},
  year = {2012},
  publisher = {IOP Publishing},
  doi={10.1088/0264-9381/29/15/155009}
}

@article{headrick2014causality,
  title = {Causality \& holographic entanglement entropy},
  author = {Headrick, Matthew and Hubeny, Veronika E and Lawrence, Albion and Rangamani, Mukund},
  journal = {Journal of High Energy Physics},
  volume = {2014},
  number = {12},
  pages = {1--36},
  year = {2014},
  publisher = {Springer},
  doi={ 10.1007/JHEP12(2014)162}
}

@article{wall2014maximin,
  title = {Maximin surfaces, and the strong subadditivity of the covariant holographic entanglement entropy},
  author = {Wall, Aron C},
  journal = {Classical and Quantum Gravity},
  volume = {31},
  number = {22},
  pages = {225007},
  year = {2014},
  publisher = {IOP Publishing},
  doi={10.1088/0264-9381/31/22/225007}
}

@article{dong2016reconstruction,
  title = {Reconstruction of bulk operators within the entanglement wedge in gauge-gravity duality},
  author = {Dong, Xi and Harlow, Daniel and Wall, Aron C},
  journal = {Physical review letters},
  volume = {117},
  number = {2},
  pages = {021601},
  year = {2016},
  publisher = {APS},
  doi={10.1103/PhysRevLett.117.021601}
}

@article{cotler2019entanglement,
  title = {Entanglement wedge reconstruction via universal recovery channels},
  author = {Cotler, Jordan and Hayden, Patrick and Penington, Geoffrey and Salton, Grant and Swingle, Brian and Walter, Michael},
  journal = {Physical Review X},
  volume = {9},
  number = {3},
  pages = {031011},
  year = {2019},
  publisher = {APS},
  doi={10.1103/PhysRevX.9.031011}
}

@article{engelhardt2021world,
  title = {A world without pythons would be so simple},
  author = {Engelhardt, Netta and Penington, Geoff and Shahbazi-Moghaddam, Arvin},
  journal = {Classical and Quantum Gravity},
  volume = {38},
  number = {23},
  pages = {234001},
  year = {2021},
  publisher = {IOP Publishing},
}

@article{Ryu:2006bv,
  author = {Ryu, Shinsei and Takayanagi, Tadashi},
  title = {{Holographic derivation of entanglement entropy from AdS/CFT}},
  eprint = {hep-th/0603001},
  archiveprefix = {arXiv},
  reportnumber = {NSF-KITP-06-11},
  doi = {10.1103/PhysRevLett.96.181602},
  journal = {Phys. Rev. Lett.},
  volume = {96},
  pages = {181602},
  year = {2006},
}

@article{Hubeny:2007xt,
  author = {Hubeny, Veronika E. and Rangamani, Mukund and Takayanagi, Tadashi},
  title = {{A Covariant holographic entanglement entropy proposal}},
  eprint = {0705.0016},
  archiveprefix = {arXiv},
  primaryclass = {hep-th},
  reportnumber = {DCPT-07-13, KUNS-2069},
  doi = {10.1088/1126-6708/2007/07/062},
  journal = {JHEP},
  volume = {07},
  pages = {062},
  year = {2007},
}

@article{Lewkowycz:2013nqa,
  author = {Lewkowycz, Aitor and Maldacena, Juan},
  title = {{Generalized gravitational entropy}},
  eprint = {1304.4926},
  archiveprefix = {arXiv},
  primaryclass = {hep-th},
  doi = {10.1007/JHEP08(2013)090},
  journal = {JHEP},
  volume = {08},
  pages = {090},
  year = {2013},
}

@article{Faulkner:2013ana,
  author = {Faulkner, Thomas and Lewkowycz, Aitor and Maldacena, Juan},
  title = {{Quantum corrections to holographic entanglement entropy}},
  eprint = {1307.2892},
  archiveprefix = {arXiv},
  primaryclass = {hep-th},
  doi = {10.1007/JHEP11(2013)074},
  journal = {JHEP},
  volume = {11},
  pages = {074},
  year = {2013},
}

@article{Engelhardt:2014gca,
  author = {Engelhardt, Netta and Wall, Aron C.},
  title = {{Quantum Extremal Surfaces: {H}olographic Entanglement Entropy beyond the Classical Regime}},
  eprint = {1408.3203},
  archiveprefix = {arXiv},
  primaryclass = {hep-th},
  doi = {10.1007/JHEP01(2015)073},
  journal = {JHEP},
  volume = {01},
  pages = {073},
  year = {2015},
}

@article{bertini_exact_2019,
  title = {Exact {{Correlation Functions}} for {{Dual-Unitary Lattice Models}} in \$1+1\$ {{Dimensions}}},
  author = {Bertini, Bruno and Kos, Pavel and Prosen, Toma{\v z}},
  year = 2019,
  month = nov,
  journal = {Physical Review Letters},
  volume = {123},
  number = {21},
  pages = {210601},
  publisher = {American Physical Society},
  doi = {10.1103/PhysRevLett.123.210601}
}

@article{cao2025gravitational,
  title={Gravitational backreaction is magical},
  author={Cao, ChunJun and Cheng, Gong and Hamma, Alioscia and Leone, Lorenzo and Munizzi, William and Oliviero, Savatore FE},
  journal={PRX Quantum},
  volume={6},
  number={4},
  pages={040375},
  year={2025},
  publisher={APS},
  doi={10.1103/z3vr-w5c5}
}

@article{susskind2016entanglement,
  title={Entanglement is not enough},
  author={Susskind, Leonard},
  journal={Fortschritte der Physik},
  volume={64},
  number={1},
  pages={49--71},
  year={2016},
  publisher={Wiley Online Library},
  doi={10.1002/prop.201500095}
}

@misc{Gottesman:1997zz,
      title={Stabilizer Codes and Quantum Error Correction}, 
      author={Daniel Gottesman},
      year={1997},
      eprint={quant-ph/9705052},
      archivePrefix={arXiv},
      primaryClass={quant-ph},
      url={https://arxiv.org/abs/quant-ph/9705052}, 
      doi={10.48550/arXiv.quant-ph/9705052}
}

@misc{Waddell:2026yhd,
    author = "Waddell, Chris and Xu, Michelle",
    title = "{Black holes as black boxes: a query lower bound on python's lunch decoding}",
    eprint = "2611.21723",
    archivePrefix = "arXiv",
    primaryClass = "quant-ph",
    reportNumber = "CERN-TH-2026-298",
    month = "11",
    year = "2026",
    doi={10.48550/arXiv.2611.21723}
}

@article{Dawson:2005blj,
    author = "Dawson, Christopher M. and Nielsen, Michael A.",
    title = "{The Solovay-Kitaev algorithm}",
    eprint = "quant-ph/0505030",
    archivePrefix = "arXiv",
    doi = "10.26421/QIC6.1-6",
    journal = "Quant. Inf. Comput.",
    volume = "6",
    pages = "081--095",
    year = "2006"
}

@article{Susskind:2014rva,
    author = "Susskind, Leonard",
    title = "{Computational Complexity and Black Hole Horizons}",
    eprint = "1403.5695",
    archivePrefix = "arXiv",
    primaryClass = "hep-th",
    doi = "10.1002/prop.201500092",
    journal = "Fortsch. Phys.",
    volume = "64",
    pages = "24--43",
    year = "2016",
    note = "[Addendum: Fortsch.Phys. 64, 44--48 (2016)]"
}

@article{Stanford:2014jda,
    author = "Stanford, Douglas and Susskind, Leonard",
    title = "{Complexity and Shock Wave Geometries}",
    eprint = "1406.2678",
    archivePrefix = "arXiv",
    primaryClass = "hep-th",
    doi = "10.1103/PhysRevD.90.126007",
    journal = "Phys. Rev. D",
    volume = "90",
    number = "12",
    pages = "126007",
    year = "2014"
}

@article{Brown:2015bva,
    author = "Brown, Adam R. and Roberts, Daniel A. and Susskind, Leonard and Swingle, Brian and Zhao, Ying",
    title = "{Holographic Complexity Equals Bulk Action?}",
    eprint = "1509.07876",
    archivePrefix = "arXiv",
    primaryClass = "hep-th",
    doi = "10.1103/PhysRevLett.116.191301",
    journal = "Phys. Rev. Lett.",
    volume = "116",
    number = "19",
    pages = "191301",
    year = "2016",
    
}

@article{Brown:2015lvg,
    author = "Brown, Adam R. and Roberts, Daniel A. and Susskind, Leonard and Swingle, Brian and Zhao, Ying",
    title = "{Complexity, action, and black holes}",
    eprint = "1512.04993",
    archivePrefix = "arXiv",
    primaryClass = "hep-th",
    doi = "10.1103/PhysRevD.93.086006",
    journal = "Phys. Rev. D",
    volume = "93",
    number = "8",
    pages = "086006",
    year = "2016"
}

@article{Couch:2016exn,
    author = "Couch, Josiah and Fischler, Willy and Nguyen, Phuc H.",
    title = "{Noether charge, black hole volume, and complexity}",
    eprint = "1610.02038",
    archivePrefix = "arXiv",
    primaryClass = "hep-th",
    reportNumber = "UTTG-16-16",
    doi = "10.1007/JHEP03(2017)119",
    journal = "JHEP",
    volume = "03",
    pages = "119",
    year = "2017"
}

@article{Belin:2021bga,
    author = "Belin, Alexandre and Myers, Robert C. and Ruan, Shan-Ming and S{\'a}rosi, G{\'a}bor and Speranza, Antony J.",
    title = "{Does Complexity Equal Anything?}",
    eprint = "2111.02429",
    archivePrefix = "arXiv",
    primaryClass = "hep-th",
    reportNumber = "CERN-TH-2021-181, YITP-22-02",
    doi = "10.1103/PhysRevLett.128.081602",
    journal = "Phys. Rev. Lett.",
    volume = "128",
    number = "8",
    pages = "081602",
    year = "2022"
}

@article{Belin:2022xmt,
    author = "Belin, Alexandre and Myers, Robert C. and Ruan, Shan-Ming and S{\'a}rosi, G{\'a}bor and Speranza, Antony J.",
    title = "{Complexity equals anything II}",
    eprint = "2210.09647",
    archivePrefix = "arXiv",
    primaryClass = "hep-th",
    reportNumber = "CERN-TH-2022-159; YITP-22-101",
    doi = "10.1007/JHEP01(2023)154",
    journal = "JHEP",
    volume = "01",
    pages = "154",
    year = "2023"
}

@article{page1993information,
  title = {Information in black hole radiation},
  author = {Page, Don N},
  journal = {Physical review letters},
  volume = {71},
  number = {23},
  pages = {3743},
  year = {1993},
  publisher = {APS},
  doi={10.1103/PhysRevLett.71.3743}
}

@article{page1993average,
  title = {Average entropy of a subsystem},
  author = {Page, Don N},
  journal = {Physical review letters},
  volume = {71},
  number = {9},
  pages = {1291},
  year = {1993},
  publisher = {APS},
  doi={10.1103/PhysRevLett.71.1291}
}

@article{maldacena2016bound,
  title = {A bound on chaos},
  author = {Maldacena, Juan and Shenker, Stephen H and Stanford, Douglas},
  journal = {Journal of High Energy Physics},
  volume = {2016},
  number = {8},
  pages = {106},
  year = {2016},
  publisher = {Springer},
  doi={10.1007/JHEP08(2016)106}
}

@article{shenker2014black,
  title = {Black holes and the butterfly effect},
  author = {Shenker, Stephen H and Stanford, Douglas},
  journal = {Journal of High Energy Physics},
  volume = {2014},
  number = {3},
  pages = {1--25},
  year = {2014},
  publisher = {Springer},
  doi={doi.org/10.1007/JHEP03(2014)067}
}

@article{basu2026stabilizer,
  title={Stabilizer complexity of Hawking radiation},
  author={Basu, Ritam and Parrikar, Onkar and Paul, Suprakash and Rajgadia, Harshit},
  journal={Physical Review D},
  volume={114},
  number={4},
  pages={046016},
  year={2026},
  publisher={APS},
  doi={10.1103/49df-l9n4}
}

@article{bhattacharya2026stabilizer,
  title={Stabilizer complexity and the Python's lunch},
  author={Bhattacharya, Abhirup and Narde, Jatin and Parrikar, Onkar and Paul, Suprakash},
  journal={arXiv preprint arXiv:2608.12472},
  year={2026},
  doi={10.48550/arXiv.2608.12472}
}

@article{cao2026state,
  title={State-dependent geometries from magic-enriched quantum codes},
  author={Cao, ChunJun and Cheng, Gong and Karthikeyan, Krishnanand and Li, Cathy and Preskill, John},
  journal={arXiv preprint arXiv:2603.13475},
  year={2026},
  doi={10.48550/arXiv.2603.13475}
}

@article{zhao_quantum_2020,
  title = {A Quantum Circuit Interpretation of Evaporating Black Hole Geometry},
  author = {Zhao, Ying},
  year = 2020,
  month = jul,
  journal = {Journal of High Energy Physics},
  volume = {2020},
  number = {7},
  pages = {139},
  issn = {1029-8479},
  doi = {10.1007/JHEP07(2020)139}
}

@article{brown_second_2018,
  title = {The {{Second Law}} of {{Quantum Complexity}}},
  author = {Brown, Adam R. and Susskind, Leonard},
  year = 2018,
  month = apr,
  journal = {Physical Review D},
  volume = {97},
  number = {8},
  eprint = {1701.01107},
  primaryclass = {hep-th},
  pages = {086015},
  issn = {2470-0010, 2470-0029},
  doi = {10.1103/PhysRevD.97.086015},
  archiveprefix = {arXiv}
}

@article{white_conformal_2021,
  title = {Conformal Field Theories Are Magical},
  author = {White, Christopher David and Cao, ChunJun and Swingle, Brian},
  year = 2021,
  month = feb,
  journal = {Physical Review B},
  volume = {103},
  number = {7},
  eprint = {2007.01303},
  primaryclass = {quant-ph},
  pages = {075145},
  issn = {2469-9950, 2469-9969},
  doi = {10.1103/PhysRevB.103.075145},
  archiveprefix = {arXiv}
}

@article{liu2026efficient,
  title={An efficient classical algorithm for OTOCs in chaotic quantum dynamics},
  author={Liu, Yunchao and Quek, Yihui and Vardhan, Shreya and Zhou, Tianci},
  journal={arXiv preprint arXiv:2611.12773},
  year={2026}
}

@article{Bettaque:2026vpl,
    author = "Bettaque, Val{\'e}rie and Swingle, Brian",
    title = "{Magic and Wormholes in the Sachdev-Ye-Kitaev Model}",
    eprint = "2602.12339",
    archivePrefix = "arXiv",
    primaryClass = "hep-th",
    month = "2",
    year = "2026"
}

@article{Shaposhnik:2026opq,
    author = "Shaposhnik, Leo and Leone, Lorenzo and Bittel, Lennart and Saraidaris, Dimitris and Jahn, Alexander and Eisert, Jens",
    title = "{Infinite magic and the emergence of the continuum}",
    eprint = "2610.20790",
    archivePrefix = "arXiv",
    primaryClass = "quant-ph",
    month = "10",
    year = "2026"
}

@article{Benedetti:2026mfy,
    author = "Benedetti, Valentin and Dabholkar, Atish and Dalmonte, Marcello",
    title = "{Universality of Magic in Local Quantum Field Theory}",
    eprint = "2607.16403",
    archivePrefix = "arXiv",
    primaryClass = "hep-th",
    month = "7",
    year = "2026"
}

@article{Akers:2018fow,
    author = "Akers, Chris and Rath, Pratik",
    title = "{Holographic Renyi Entropy from Quantum Error Correction}",
    eprint = "1811.05171",
    archivePrefix = "arXiv",
    primaryClass = "hep-th",
    doi = "10.1007/JHEP05(2019)052",
    journal = "JHEP",
    volume = "05",
    pages = "052",
    year = "2019"
}

@article{Dong:2018seb,
    author = "Dong, Xi and Harlow, Daniel and Marolf, Donald",
    title = "{Flat entanglement spectra in fixed-area states of quantum gravity}",
    eprint = "1811.05382",
    archivePrefix = "arXiv",
    primaryClass = "hep-th",
    doi = "10.1007/JHEP10(2019)240",
    journal = "JHEP",
    volume = "10",
    pages = "240",
    year = "2019"
}

@article{pastawski_holographic_2015,
  title = {Holographic Quantum Error-Correcting Codes: {{Toy}} Models for the Bulk/Boundary Correspondence},
  shorttitle = {Holographic Quantum Error-Correcting Codes},
  author = {Pastawski, Fernando and Yoshida, Beni and Harlow, Daniel and Preskill, John},
  year = 2015,
  month = jun,
  journal = {Journal of High Energy Physics},
  volume = {2015},
  number = {6},
  eprint = {1503.06237},
  primaryclass = {hep-th, physics:quant-ph},
  pages = {149},
  issn = {1029-8479},
  doi = {10.1007/JHEP06(2015)149},
  archiveprefix = {arXiv}
}

\end{document}